\documentclass[acmsmall,nonacm]{acmart}

\AtBeginDocument{%
	}

\usepackage[utf8]{inputenc}
\usepackage{xspace}
\usepackage{algorithm}
\usepackage[noend]{algpseudocode}
\usepackage{amsmath}
\usepackage{amsthm}
\usepackage{amsfonts}
\usepackage{mathtools}
\usepackage{textcomp}
\usepackage{stmaryrd}
\usepackage{varwidth}
\usepackage{graphicx}
\usepackage{mathrsfs}
\usepackage{tabularx}
\usepackage{pifont}
\usepackage{diagbox}
\usepackage{booktabs}
\usepackage{makecell}
\usepackage{xcolor}
\usepackage{colortbl} 
\usepackage[framemethod=tikz]{mdframed}

\usepackage[capitalise,noabbrev]{cleveref}

\usepackage{tikz}
\usetikzlibrary{automata,graphs,positioning,chains,arrows,snakes,decorations.pathmorphing,shapes.geometric,arrows.meta}

\usepackage{xstring}

\algnewcommand{\Input}{\item[\textbf{Input:}]}

\usepackage{todonotes}

\newcommand{\set}[1]{\left\{ #1 \right\}}
\newcommand{\setcond}[2]{\left\{ #1 \, \middle| \, #2 \right\}}

\newcommand{\N}{\mathbb{N}}
\newcommand{\Q}{\mathbb{Q}}
\newcommand{\R}{\mathbb{R}}

\newcommand{\dom}{\mathsf{dom}}

\newcommand{\var}{\mathsf{var}}

\newcommand{\vardown}{\mathsf{var}}
\newcommand{\varup}{\mathsf{var}^{c}}

\newcommand{\makeset}{\mathsf{set}}

\newcommand{\dec}{\mathsf{dec}}

\newcommand{\poly}{\mathsf{poly}}

\newcommand{\PT}{\mathsf{PT}}

\newcommand{\graphG}{\mathcal G}

\newcommand{\graphH}{\mathcal H}
\newcommand{\graphK}{\mathcal K}

\newcommand{\graphclassA}{\mathfrak A}

\newcommand{\strucA}{\mathcal A}
\newcommand{\strucB}{\mathcal B}

\newcommand{\fec}{\operatorname{\rho^{\ast}}}

\newcommand{\tw}{\operatorname{\mathsf {tw}}}
\newcommand{\pw}{\operatorname{\mathsf {pw}}}
\newcommand{\td}{\operatorname{\mathsf {td}}}

\newcommand{\FDwidth}[2]{(#1,#2)\text{-}\mathsf{width}}
\newcommand{\Fwidth}[1]{#1\text{-}\mathsf{width}}

\newcommand{\fhtw}{\operatorname{\mathsf {fhtw}}}
\newcommand{\fhpw}{\operatorname{\mathsf {fhpw}}}
\newcommand{\fhtd}{\operatorname{\mathsf {fhtd}}}

\newcommand{\adw}{\operatorname{\mathsf {adw}}}
\newcommand{\adpw}{\operatorname{\mathsf {adpw}}}
\newcommand{\add}{\operatorname{\mathsf {add}}}

\newcommand{\subw}{\operatorname{\mathsf {subw}}}
\newcommand{\subpw}{\operatorname{\mathsf {subpw}}}
\newcommand{\subd}{\operatorname{\mathsf {subd}}}

\newcommand{\classTD}{\mathsf {TD}}
\newcommand{\classPD}{\mathsf {PD}}
\newcommand{\classITD}{\mathsf {ITD}}

\newcommand{\classFEC}{\mathsf {FEC}}
\newcommand{\classFIS}{\mathsf {FIS}}
\newcommand{\classSUB}{\mathsf {SUB}}

\newcommand{\ctc}{$\{\cup,\times\}$-circuit}

\newcommand{\ctf}{$\{\cup,\times\}$-formula}

\newcommand{\cdecc}{$\{\cup, \dec \}$-circuit}

\newcommand{\Ctc}{$\{\cup,\times\}$-Circuit}
\newcommand{\Ctf}{$\{\cup,\times\}$-Formula}
\newcommand{\Cdecc}{$\{\cup, \dec \}$-Circuit}

\newcommand{\ucp}[1]{$\set{\cup, \times}$-$\Hom(#1)$}

\newcommand{\img}{\operatorname{img}}

\newcommand{\Hom}{\ensuremath{\operatorname{Hom}}}

\newcommand{\restrict}{\!\! \restriction}

\DeclareMathOperator*{\argmax}{arg\,max}

\newtheorem{remark}{Remark}

\newtheorem{proof_claim}{Claim}

\newenvironment{subproof}{%
	\begin{proof}[Proof of Claim]
	}{%
	\end{proof}
}

\mdtheorem[
linecolor=black,
frametitlefont=\sffamily\bfseries\color{black},
frametitlebackgroundcolor=lightgray,
]{Def}[theorem]{Definition}

\newcommand{\problemname}[1]{\textsc{#1}}

\newcommand{\problemhalf}[3]{%
  \fbox{%
  \begin{minipage}{0.47\linewidth}
  \begin{tabularx}{\linewidth}{@{} l X}
    \multicolumn{2}{@{}l}{\problemname{#1}} \\
    \textbf{Input:} & #2 \\
    \textbf{Problem:} & #3
  \end{tabularx}
  \end{minipage}}%
}

\usepackage{tikz}
\newcommand{\diagheader}[2]{%
	\begin{tikzpicture}[baseline=(c.center)]
		\node[inner sep=0pt, minimum width=4.6em, minimum height=3em] (c) {};
		\draw[line width=0.4pt] (c.north west) -- (c.south east);
		\node[anchor=north east, inner sep=1.5pt] at (c.north east) {#2};
		\node[anchor=south west, inner sep=1.5pt] at (c.south west) {#1};
	\end{tikzpicture}%
}

\definecolor{newcell}{HTML}{E3EDF7}  
\newcommand{\known}[2]{\makecell{#1\\[-1pt]{\footnotesize #2}}}
\newcommand{\newm}[1]{\cellcolor{newcell}\makecell{#1\\[-1pt]{\footnotesize\textbf{new}}}}

\renewcommand{\operatorname}[1]{\mathsf{#1}}

\algrenewcommand\algorithmicindent{1.3em}%
\algnewcommand\algorithmicforeach{\textbf{for each}}
\algdef{S}[FOR]{ForEach}[1]{\algorithmicforeach\ #1\ \algorithmicdo}

\renewcommand\footnotetextcopyrightpermission[1]{}

\title{A Tractable Circuit Map For Join Queries}

\author{A. Tjaden Schoell}
\affiliation{\institution{Univ.~Artois, CNRS, Centre de Recherche en Informatique de Lens (CRIL)}\country{France}}
\email{schoell@cril.fr}
\author{Harry Vinall-Smeeth}
\affiliation{\institution{RWTH Aachen}\country{Germany}}
\email{vinall-smeeth@lics.rwth-aachen.de}



\begin{document}
	

 \begin{abstract}
One of the most fundamental tasks in database theory is evaluating join queries. Since the answer set may be exponentially large, it is natural to represent it in a succinct data-structure; this is the framework of \emph{factorised databases}. But what data-structure should we use for our representation? There are two desirable properties: succinctness and algorithmic tractability. However, these may be in tension with each other. The key aim of this paper is to begin the systematic process of mapping out this trade-off. 

In keeping with the existing literature, we focus on (subclasses of) {\ctc}s (also known as d-representations). The main question studied in previous work is: given a join query $Q$ what is the best guarantee we can give on the size of a {\ctc} representing $Q(D)$ for a database $D$? We ask the same question for various subclasses of {\ctc}s, in particular those corresponding to \emph{f-representations} and to (non-deterministic) (ordered) read-once branching programs. We adapt existing upper bounds to this setting and show (often matching) lower bounds. Through this we are able to exactly quantify the trade-off of using different representation formats on different queries. Our (unconditional) lower bounds are proved in a unified and novel framework which connects circuit size to certain pursuit-evasion games. It turns out this framework allows us to achieve extremely fine-grained lower bounds. As one concrete application we show that $Q(D)$ admits $O(\|D\|)$-sized {\ctc}s iff $Q$ is $\alpha$-acyclic.
\end{abstract}

\maketitle

\begin{acks}
Harry Vinall-Smeeth: Funded by the European Union (ERC, SymSim, 101054974). Views and opinions expressed
are those of the author(s) and do not necessarily reflect those of the European Union or the ERC.
Neither the European Union nor the granting authority can be held responsible for them.
\end{acks}

	\section{Introduction} \label{s:intro}

	The succinct representation of query results has become an important strand of database theory in recent years, building on the \emph{factorised databases} framework of Olteanu and Z{\'{a}}vodn{\'{y}}~\cite{DBLP:conf/icdt/OlteanuZ12}. The idea is to represent a large query result in a compact data structure, that allows for key algorithmic tasks (such as counting, enumerating, or sampling the query answer) to be performed  efficiently.

	This naturally leads to the question: which data structure should we use? Broadly speaking we would like our representation to be both as \emph{succinct} and as \emph{algorithmically tractable} as possible. However, if we want a representation format which supports certain efficient algorithms, we may have to accept a size increase. The key aim of this paper is to begin the systematic process of mapping out this trade-off for representations of the answers to join queries.  

	 We focus on subclasses of {\ctc}s (originally called d-representations). A {\ctc} represents the query answer by a circuit, whose inputs are mappings of single variables which are then combined at internal union and Cartesian product gates, see Figure~\ref{fig:example-circ}. We focus on these formats for two main reasons. Firstly, {\ctc}s are (to the best of our knowledge) the most succinct representation format considered in the literature. Secondly, many join query algorithms can be recast as computing a {\ctc} of the query answer. This is because common techniques in the area, such as dynamic programming over tree-decompositions, can be seem as computing a circuit; we will see examples of this in Section~\ref{s:circuit-def-and-upper-bounds}.

	It is convenient (and standard) to view join query answers as a set of homomorphisms $\Hom(\strucA, \strucB)$ from one relational structure $\strucA$ (`the query'), to another $\strucB$ (`the database'), see e.g. \cite[Section 2.2]{DBLP:journals/talg/FockeGRZ25}. 
	For a fixed class of structures $\graphclassA$ and a subclass $\mathcal{C}$ of the {\ctc}s we want to understand the complexity of the following problem: given a structure $\strucA \in \graphclassA$ and another structure $\strucB$ compute a circuit $C \in \mathcal{C}$ representing $\Hom(\strucA, \strucB)$. In other words, for which classes of queries can we efficiently represent the query answer  in $\mathcal{C}$ over any databases. We study the classical \emph{data-complexity} setting, where we
	measure the complexity in terms of $N$, the size of $\strucB$.

By now we have a reasonable (although still incomplete) understanding of this problem if $\mathcal{C}$ is the class of all {\ctc}s. 
The problem is in polynomial time (in data-complexity) iff $\graphclassA$ has bounded \emph{submodular width} \cite{DBLP:journals/jacm/Marx13,DBLP:journals/pacmmod/KhamisNS26,DBLP:conf/icdt/BerkholzV26}. In more detail, in time  
 $N^{O(w)}$ we can compute a  {\ctc} for $\Hom(\strucA, \strucB)$ \cite{DBLP:journals/jacm/Marx13,DBLP:journals/pacmmod/KhamisNS26}, where $w$ is the \emph{submodular width} of $\strucA$. Moreover, every {\ctc} computing  $\Hom(\strucA, \strucB)$ has size at least $N^{\Omega(w^{1/4})}$ \cite{DBLP:conf/icdt/BerkholzV26}. In the bounded arity regime, we have a tighter understanding: the complexity is $N^{\Theta(w)}$, where $w$ is the \emph{tree-width} of $\strucA$ \cite{DBLP:conf/icdt/BerkholzV26,DBLP:conf/icdt/OlteanuZ12}.

However, the complexity has not been systematically investigated in the same way for proper subclasses of the {\ctc}s . In this paper, we begin this process by focusing on (non-deterministic) (ordered) \emph{read-once branching programs}, and \emph{f-representations}. In the bounded arity regime we are able to pin down the complexity of representing $\Hom(\strucA, \strucB)$ in these representation formats, even with respect to combined complexity. The following gives a flavour of our results. 

\begin{theorem} \label{thm:intro-pathwidth}
Let $\graphclassA$ be a class of structures of bounded arity. Then the following are equivalent:
\begin{enumerate}
	\item $\graphclassA$ has bounded pathwidth,
	\item given $\strucA \in \graphclassA$ and a second structure $\strucB$ we can compute an ordered read-once branching program computing $\Hom(\strucA, \strucB)$ in time $\poly(\|\strucA\| + \|\strucB\|)$,
	\item given $\strucA \in \graphclassA$ and a second structure $\strucB$ we can compute a non-deterministic read-once branching program computing $\Hom(\strucA, \strucB)$ in time $\poly(\|\strucA\| + \|\strucB\|)$,
\end{enumerate}	
\end{theorem}

We make some remarks on this. Firstly, while in general removing the ordered requirement and adding non-determinism makes read-once branching programs much more succinct~\cite{DBLP:journals/jair/DarwicheM02}, the equivalence of (2) and (3) shows this is not the case for representing join query answers. Secondly, our results do not rely on any unproven complexity theoretic hypothesis. Thirdly, we obtain bounds which are more fine-grained than those appearing in Theorem~\ref{thm:intro-pathwidth}; we show that the complexity is $N^{\Theta(w)}$ where $w$ is the maximum path-width of a structure in $\graphclassA$.
We obtain an analogous result for f-representations, where the relevant width-parameter is \emph{tree-depth} rather than pathwidth.

We now justify our focus on these representation formats. 
Firstly, (ordered) read once branching programs are an old and influential data structure, that enjoy extremely strong algorithmic properties, see e.g.~\cite{DBLP:journals/tc/Bryant86, DBLP:books/sp/MeinelT98, DBLP:journals/jair/DarwicheM02}. Crucially, they have several algorithmic advantages over {\ctc}s. For example, they admit a more efficient membership test, can be complemented in polynomial time, and the ordered variant is \emph{canonical}. There is also a much more efficient approximate counting algorithm for the non-deterministic version, compared to {\ctc}s \cite{DBLP:conf/icdt/MeelC25,DBLP:conf/soda/MeelC26}. Therefore, it may be desirable to represent a query result as a (non-deterministic) (ordered) read-once branching program, as opposed to as a {\ctc};  our results quantify the succinctness cost of this.

Secondly, f-representations are one of the two original representation formats introduced in the factorised databases literature~\cite{DBLP:conf/icdt/OlteanuZ12}.
These are exactly the {\ctc}s where the underlying graph of the circuit is a tree; for this reason we call them {\ctf}s. Our interest in this model is mainly theoretical: we want to understand what join queries we can evaluate without a cache. 
We should also note that f-representations have formed the basis of several practical implementations of factorised databases, for example~\cite{DBLP:journals/pvldb/BakibayevOZ12,mhedhbi2023graphflowdb}; thus we explore the limits of this approach.

We also obtain results in the more challenging unbounded arity setting; in fact these results imply our bounded arity results. We give a summary of our main results in Section~\ref{sec:main-results} once we have introduced the necessary preliminaries. 
Towards this we introduce new (but we believe natural) width parameters (Section~\ref{sec:prelims}), adapt existing upper bounds (Section~\ref{ss:known-bounds}), and prove unconditional circuit lower bounds (Sections \ref{sec:main-tech} and ~\ref{sec:unbounded-arity}). These lower bounds are our main technical contribution. For this we introduce a new technique which connects circuit size, to certain \emph{pursuit-evasion games} (e.g. the well-known cops and robbers game). For each lower bound we connect a suitable width parameter to an appropriate game. Some of these were known, but some are new, for instance we introduce a game characterising \emph{adaptive width}. Then given a circuit $C$ in our class, we show that each output of $C$, can be associated with a winning strategy to our game. From this we are able to prove lower bounds; we explain this in much more detail in Section~\ref{sec:main-tech}.

This framework enables us to prove fine-grained lower bounds and we are able to improve previous lower bounds on {\ctc}s. As one application we characterise exactly the classes of queries admitting linear sized {\ctc}s, which can be seen as an (unconditional) circuit version of the well-known (conditional) linear time dichotomy for join query evaluation \cite{DBLP:conf/csl/BaganDG07,DBLP:phd/hal/BraultBaron13}. 

 \begin{theorem} \label{thm:alpha-acyclic}
	A class of structures $\graphclassA$ is $\alpha$-acyclic iff given $\strucA \in \graphclassA$ and a second structure $\strucB$ we can compute a {\ctc} computing $\Hom(\strucA, \strucB)$ in time $\poly(\|\strucA\| + \|\strucB\|)$.
\end{theorem}

Given the recent refutation of well-believed conjectures in fine-grained complexity~\cite{DBLP:journals/corr/abs-2610-06783,Claude2026ETH,OpenAI2026ETH}, we believe that our approach, which gives fine-grained unconditional lower bounds against particular algorithmic techniques, is increasingly relevant. More concretely, our work begins the task of mapping out the trade-offs of using different representation formats to represent join query results. 

\paragraph*{Further Related Work}
Our approach is inspired by the area of knowledge compilation, a sub-area of artificial intelligence which studies the representation of Boolean functions \cite{DBLP:journals/jair/DarwicheM02}. The representation formats studied in this paper can all be viewed as multi-valued generalisations of formats studied in knowledge compilation. Indeed, the interaction between knowledge compilation and database theory has been very productive in recent years, see~\cite{DBLP:journals/sigmod/AmarilliC24} for a survey. The key point is that we can impose various properties on  {\ctc}s to get a whole zoo of representation formats. We can then study the trade-offs of using these formats. 

We should also mention a recent line of work which studies the size of algebraic circuits for sum-product polynomials over various semirings~\cite{DBLP:conf/mfcs/KomarathN26,DBLP:journals/pacmmod/FanKZ24,DBLP:journals/pacmmod/FanKZ25,DBLP:journals/algorithmica/KomarathPR23}. 
Such circuits are in general incomparable to {\ctc}s. For example, their hard instances are often complete graphs (or higher arity generalisations), which in our setting can be easily factorised via the $\times$-gate. On the other hand, they do not only work over the Boolean semiring but also e.g. the tropical semiring. 
We refer the reader to \cite[Appendix A]{DBLP:journals/corr/abs-2503-20438}, the full version of \cite{DBLP:conf/icdt/BerkholzV26}, for a more detailed comparison.

Finally, our work is obviously related to work on evaluating, counting, or enumerating join queries for which conditional dichotomy results are known. For example, we know (conditionally) that a class of queries of bounded arity admits counting in polynomial time iff it has bounded tree-width \cite{DBLP:journals/tcs/DalmauJ04}. Moreover, for a general class of queries (of potentially unbounded arity) the decision version is \emph{fixed-parameter tractable} iff the class has bounded submodular width \cite{DBLP:journals/jacm/Marx13}.

	\section{Preliminaries} \label{s:prelims}


\label{sec:prelims}
\paragraph*{Basic Notation}

For a $k$-tuple $\bar{a}$ we write $a_i$ to denote its $i$-th entry, that is $\bar{a}:= (a_1, \dots, a_k)$. Moreover, we write $\makeset(\bar a) = \set{a_1, \dots, a_k}$, that is the set whose elements are the entries of $\bar{a}$. 
Given a positive integer $n$ we write $[n] := \set{1,2,\dots,n}$.
For a function $f: X \to Y$ and $Z \subseteq X$, we write $f\restrict_Z$ for the restriction of $f$ to $Z$.
Given a second function $g \colon X' \to Y'$ with $X \cap X' = \emptyset$, we let $f \times g\colon X \cup X' \to Y \cup Y'$ with $(f \times g)(x) := f(x)$, if $x \in X$, and $(f \times g)(x) := g(x)$ otherwise.

For a set of functions $F$ with domain $X$ and a set of functions $G$ with domain $X'$ we define $F \times G := \{f \times g \mid f \in F, g \in G\}$.
Let $F$ be a set of functions $f\colon X \to Y$. For an element $x \in X$, we denote the \emph{image of $x$ under $F$} by $\img_F(x) := \{f(x) \mid f \in F\}$.

\paragraph*{Graphs and Hypergraphs}

A \emph{hypergraph} $\graphH = (V,E)$ is a pair where $V$ is a finite set of vertices and $E \subseteq 2^V \setminus \{ \emptyset\}$ is a finite set of (hyper)edges. We also denote the vertex set of $\graphH$ by $V(\graphH)$ and the edge set by $E(\graphH)$. A subhypergraph of $\graphH$ is a hypergraph $\graphH' = (V', E')$ with $V' \subseteq V$ and $E' \subseteq E$. Given $X \subseteq V$, we write $\graphH[X]$ to denote the \emph{hypergraph induced by $X$ in $\graphH$}, i.e. $\graphH[X] = (X, \setcond{e \cap X}{e \in E,e \cap X \not= \emptyset})$. If every $e \in E$ has size two then we say that $\graphH$ is a \emph{graph}. Therefore, by graph we always mean an undirected graph without self-loops. We will need  directed graphs to define our circuit model; we always make it explicit when a graph is directed.
The \emph{Gaifman graph} of a hypergraph $\graphH$ is the graph with vertex set $V(\graphH)$, and edges $\{u,v\}$ for every $u,v \in V(\graphH)$ that occur together in a hyperedge of $\graphH$.

A \emph{path} in a hypergraph $\graphH$ from a vertex $u$ to a vertex $v$ is a
tuple of vertices
$P = (v_1,\dots,v_k)$
 such that $v_1 = u$, $v_k = v$, and for all $i \in [k-1]$ there exists a hyperedge $e_i \in E(\graphH)$ such that $\{v_i,v_{i+1}\} \subseteq e_i$.
A hypergraph $\graphH$ is \emph{connected} if there is a path from $u$ to $v$ for every two distinct vertices $u,v \in V(\graphH)$.
A \emph{connected component} of a hypergraph $\graphH$ is a maximal connected subhypergraph.

An \emph{edge cover} for a hypergraph $\graphH$ is a subset  $S \subseteq E(\graphH)$ of the edges of $\graphH$ such that $\bigcup S = V(\graphH)$.
We define $\rho(\graphH)$, the \emph{edge cover number of $\graphH$}, to be the minimum size of an edge cover.
The fractional relaxation of an edge cover of $\graphH$ is a \emph{fractional edge cover of $\graphH$}, i.e. a function $\gamma\colon E(\graphH) \to [0,1]$ such that $\sum_{e \ni v} \gamma(e) \geq 1$ for all $v \in V(\graphH)$.
We write $\classFEC(\graphH)$ for the set of all fractional edge covers of $\graphH$ and define the \emph{fractional edge cover number} to be $\fec(\graphH) := \min_{\gamma \in \classFEC(\graphH)}
\left( \sum_{e \in E(\graphH)} \gamma(e) \right)$.

For every $X \subseteq V(\graphH)$, we define
$\rho^*_{\graphH}(X) := \rho^*(\graphH[X])$.
It will also sometimes be useful to work with the dual linear program. A \emph{fractional independent set}, of a hypergraph $\graphH$ is a function $x\colon V(\graphH) \to [0,1]$ such that for all $e \in E(\graphH)$ we have that $\sum_{v\in e} x(e) \leq 1$.
For a set of nodes $S \subseteq V(\graphH)$, we define $x(S):= \sum_{v \in S} x(v)$.
We write $\classFIS(\graphH)$ for the set of all fractional independent sets of $\graphH$ and define the \emph{fractional independent set number of $\graphH$} to be
\[
\alpha^*(\graphH) := \max_{x \in \classFIS(\graphH)}x(V(\graphH)).
 := \max_{x \in \classFIS(\graphH)}
 \left( \sum_{v \in V(\graphH)} x(v) \right).
\]
Observe, that by linear program duality $\rho^*(\graphH) = \alpha^*(\graphH)$ for every hypergraph $\graphH$.

The set $\classSUB(\graphH)$ of \emph{polymatroids of $\graphH$}, 
are those functions $b\colon 2^{V(\graphH)} \to \R^{\ge 0}$ with $b(\emptyset) =0$ such that
 \begin{itemize}
 	\item submodular: for all $X,Y \subseteq V(\graphH)$, we have  $b(X) + b(Y) \geq b(X \cap Y) + b(X \cup Y)$,
 	\item monotone: $b(X) \leq b(Y)$ for all $X \subseteq Y \subseteq V(\graphH)$, and 
 	\item edge-dominated: $b(e) \le 1$ for all $e \in E(\graphH)$.
 \end{itemize}
Note that $\classFIS(\graphH) \subseteq \classSUB(\graphH)$.
When $\graphH$ is clear from the context, we omit it and write e.g. $\classSUB$ instead of $\classSUB(\graphH)$ and $\rho^{\ast}$ instead of $\rho^{\ast}_{\graphH}$.

\paragraph*{Decompositions}

A tree decomposition of a hypergraph decomposes the hypergraph into pieces which fit together in a tree-like way. If each of these pieces is `simple', then many algorithmic problems become tractable. We can measure simplicity in different  ways, leading to various \emph{width measures}, see \cite{DBLP:journals/cj/HlinenyOSG08} for a survey.
Formally, a \emph{tree decomposition} of a hypergraph $\graphH$ is a pair $(T, \beta)$ consisting of a tree $T$ and a function $\beta \colon V(T) \to 2^{V(\graphH)}$ satisfying (1) for every edge $e \in E(\graphH)$ there exists a node $t \in V(T)$ such that $e \subseteq \beta(t)$ and (2) for each $v \in V(\graphH)$ the set $\beta^{-1}(v) := \{t \in V(T) \mid v \in \beta(t)\}$ is non-empty and connected in $T$. We call each set $\beta(t)$ a \emph{bag} of $(T, \beta)$.
Observe that a tree decomposition of a hypergraph is also a tree decomposition of its Gaifman graph.

We consider two restricted types of tree-decompositions. A \emph{path decomposition} is a tree decomposition $(T, \beta)$, where $T$ is a path. Moreover, an \emph{inflationary tree decomposition} is a rooted tree decomposition $(T, \beta)$, such that $\beta(p) \subseteq \beta(t)$ for every non-root node $t$ with parent $p$.
We write $\classTD(\graphH)$, $\classPD(\graphH)$, and $\classITD(\graphH)$ for the classes of all tree-decompositions, path-decompositions, and inflationary tree-decompositions respectively. Again, we usually drop the reference to $\graphH$.

\paragraph*{Width Measures} \label{par:width-measures}
We now introduce a framework for the width measures studied in this work. This extends the approach of Marx~\cite{DBLP:journals/jacm/Marx13}, which in turn builds on the framework introduced by Adler~\cite{DBLP:phd/basesearch/Adler06}.
Let $\graphH$ be a hypergraph and let $f \colon 2^{V(\graphH)} \to \R$. Then the $f$-width of a tree-decomposition $(T, \beta)$ of $\graphH$ is $\Fwidth{f}((T, \beta)) :=
\max_{t\in V(T)} f\left( \beta(t) \right)$.

Given a set $\mathcal{F}$ of functions $f\colon 2^{V(\graphH)} \to \R$ and a set of tree-decompositions $\mathcal{T} \subseteq \classTD(\graphH)$, the $\mathcal{F}$-width of $\graphH$ relative to $\mathcal{T}$ is:
\[
\begin{aligned}
	\FDwidth{\mathcal{F}}{\mathcal{T}}(\graphH)
	&:= \sup\nolimits_{f \in \mathcal{F}} \; \min\nolimits_{(T, \beta) \in \mathcal{T}} \; \Fwidth{f}\bigl((T, \beta)\bigr).
\end{aligned}
\]
If $\mathcal{F} = \set{f}$ for some function $f$, then we write $\FDwidth{f}{\mathcal{T}}(\graphH) := \FDwidth{\mathcal{F}}{\mathcal{T}}(\graphH)$ and if $\mathcal{T} = \classTD$, we omit this parameter.
By choosing appropriate $\mathcal{F}$ and setting $\mathcal{T} \in \set{\classTD, \classPD,\classITD}$, we obtain a large number of width measures which will be relevant for this work (see Table~\ref{tab:width-measures}).

Firstly, let $f$ be the function $X \mapsto |X|$, which we denote by $|\cdot|$. Then $\Fwidth{(|\cdot|-1)}(\graphH)$ is the \emph{tree-width of $\graphH$}.
 Similarly,  $\FDwidth{|\cdot|-1}{\classPD}(\graphH)$ is the 
 \emph{path-width of $\graphH$} and $\FDwidth{|\cdot|}{\classITD}(\graphH)$ 
 is the \emph{tree-depth of $\graphH$}, which we denote by $\pw(\graphH)$ and $\td(\graphH)$ respectively. 
 These are all well-studied parameters, especially in the graph setting, and it is easy to see that the tree-width, path-width and tree-depth of a hypergraph coincide with their value on its Gaifman graph.
 Note that the $-1$ in the definition of tree-width and path-width is to ensure that trees and paths have tree-width one and path-width one respectively. 
 The standard tree-depth definition is via elimination trees~\cite{DBLP:journals/ejc/NesetrilM06}; Fan, Koutris, and Zhao~\cite{DBLP:journals/pacmmod/FanKZ24} introduce inflationary tree decomposition and describe their correspondence to elimination trees, which implies the equivalence to the usual definition of tree-depth.
 
 \begin{example}
 	Trees have tree-width one and paths have path-width one. This is the reason for having the $-1$ in the definitions of these measures. 
 	On the other hand, the path-width of a complete binary tree of height $h$ is $\lceil h/2 \rceil$ and its tree-depth is $h+1$. Moreover, the tree-depth of a path of length $h$ is $\Theta(\log(h))$. 
 	More generally, for all hypergraphs $\graphH$ we have $\tw(\graphH) \le \pw(\graphH) \le \td(\graphH) - 1$, and the gap between tree-width and path-width as well as between path-width and tree-depth, can be arbitrarily large. 
 \end{example}

Another important width measure is the \emph{fractional hypertree-width} $\fhtw(\graphH)$ which is the $\Fwidth{\rho^{\ast}}$. We define the \emph{fractional hyperpath-width} $\fhpw(\graphH)$ as the $\FDwidth{\rho^{\ast}}{\classPD}$, and the \emph{fractional hypertree-depth} $\fhtd(\graphH)$ as the $\FDwidth{\rho^{\ast}}{\classITD}$.
Recall that $\classFIS(\graphH)$ is the class of all fractional independent sets of $\graphH$.
With it, we can rewrite the fractional hypertree-width as
\begin{align*}
	\fhtw(\graphH)
	&=
	\min\nolimits_{(T, \beta) \in \classTD(\graphH)} 
	\left(\max\nolimits_{t\in V(T)}
	\left(\max\nolimits_{x \in \classFIS(\graphH)}
	x(\beta(t))
	\right)
	\right).
\end{align*}
This can be interpreted as using one tree-decomposition of minimal width for any fractional independent set on the graph.
If we use a tree-decomposition depending on the chosen fractional independent set,
we get the \emph{adaptive width}~\cite{DBLP:journals/mst/Marx11} with $\adw(\graphH) := \Fwidth{\classFIS}(\graphH)$. More general is the submodular width $\subw(\graphH):= \Fwidth{\classSUB}(\graphH)$. We also introduce versions of these parameters over path decompositions and inflationary tree-decompositions, see Table~\ref{tab:width-measures}. 
Throughout the paper, we give lower and upper bounds on circuit sizes, which explain when the computation of certain circuits is tractable, where the circuits compute homomorphisms between structures.
The exact definition of the problem, the notion of tractability we use, as well as the relevant circuit classes, are described in \cref{sec:circuits}. Here we quantitatively compare these width measures.

We begin by showing some very general (non-strict) inequalities.
First, by definition holds $\FDwidth{\classFIS}{\mathcal{T}}(\strucA) \leq \FDwidth{\classFIS}{\mathcal{T'}}(\strucA)$ if $\mathcal{T'} \subseteq \mathcal{T}$.
Further we obtain the following result.
\begin{lemma}
	Let $\strucA$ be a $\sigma$-structure, and $\mathcal{T}$ be a class of tree decompositions. Then
	\begin{align*}
		\FDwidth{\classFIS}{\mathcal{T}}(\strucA) \leq \FDwidth{\classSUB}{\mathcal{T}}(\strucA) \leq \FDwidth{\rho^*}{\mathcal{T}}(\strucA) \leq \FDwidth{|\cdot|}{\mathcal{T}}(\strucA).
	\end{align*}
\end{lemma}
\begin{proof}
	$\FDwidth{\classFIS}{\mathcal{T}}(\strucA) \leq \FDwidth{\classSUB}{\mathcal{T}}(\strucA)$ holds, since $\classFIS \subseteq \classSUB$, and furthermore $\FDwidth{\rho}{\mathcal{T}}(\strucA) \leq \FDwidth{|\cdot|}{\mathcal{T}}(\strucA)$, since $\rho^*(\strucA) \leq |A|$.
	Marx~\cite[Proposition~3.7]{DBLP:journals/jacm/Marx13} implicitly shows that$\FDwidth{\classSUB}{\mathcal{T}}(\strucA) \leq \FDwidth{\rho}{\mathcal{T}}(\strucA)$.
\end{proof}
\noindent These can be combined to attain the following matrix of non-strict inequalities.
\begin{corollary}
	\label[corollary]{cor:inequalities}
	Let $\strucA$ be a $\sigma$-structure. Then
	\[
	\begin{array}{c@{\quad}c@{\quad}c@{\quad}c@{\quad}c@{\quad}c@{\quad}c}
		\adw(\strucA) & \leq & \subw(\strucA)& \leq & \fhtw(\strucA) & \leq & \tw(\strucA) + 1 \vspace{-6pt}\\
		\rotatebox{270}{$\leq$} & & \rotatebox{270}{$\leq$} & & \rotatebox{270}{$\leq$} & & \rotatebox{270}{$\leq$} \vspace{2pt}\\
		\adpw(\strucA) & \leq & \subpw(\strucA) & \leq & \fhpw(\strucA) & \leq & \pw(\strucA) + 1 \vspace{-6pt} \\
		\rotatebox{270}{$\leq$} & & \rotatebox{270}{$\leq$} & & \rotatebox{270}{$\leq$} & & \rotatebox{270}{$\leq$} \vspace{2pt}\\
		\add(\strucA) & \leq & \subd(\strucA) & \leq & \fhtd(\strucA) & \leq & \td(\strucA).
	\end{array}
	\]
\end{corollary}
If $|A| = 1$ it is easy to see, that all measures coincide and the inequalities turn into equalities.
But can every (non-strict) inequality be made strict by some structure?
Do there maybe even exist classes of structures, where one measure is bounded, while the other is unbounded for every such pair of structures?
Or even stronger, do there exist classes of graphs where, where one measure is bounded, while the other is unbounded?

On the (graph) class of trees, the tree-width is bounded (by 1), while the path-width is unbounded. Parallelly, on the class of paths, the path-width is bounded (by 1), while the tree-depth is unbounded.
This answers the question for the horizontal inequalities in \cref{cor:inequalities}.
Does the same idea work for the vertical inequalities?

Many of the vertical inequalities can be made strict, even on graphs.
For the $4$-cycle $\mathcal{C}_4$ holds $\subw(\mathcal{C}_4) < \fhtw(\mathcal{C}_4) < \tw(\mathcal{C}_4)$. The same applies to path-width and tree-depth based measures.
Furthermore, recently Lanzinger, Merkl, and Suciu~\cite{DBLP:journals/corr/abs-2609-40018} showed that there exists a graph $\graphG$ such that $\adw(\graphG) < \subw(\graphG)$, we conjecture  that the same should hold for the path-width and the tree-depth versions.

However, for any graph $\graphG$ it holds
\[
\FDwidth{|\cdot|}{\mathcal{T}}(\graphG) \leq \FDwidth{\classFIS}{\mathcal{T}}(\graphG) \cdot 2,
\] 
since the fractional independent set assigning weight $1/2$ to every vertex yields a lower bound.
Hence, on classes of graphs the $\FDwidth{|\cdot|}{\mathcal{T}}$ is bounded iff the $\FDwidth{\classFIS}{\mathcal{T}}$ is bounded.

But are there such classes of structures?
Consider the class of structures that have one relation with a tuple containing all elements of the universe. Then it is easy to see that $\FDwidth{\rho^*}{\mathcal{T}}$ is bounded, but $\FDwidth{|\cdot|}{\mathcal{T}}$ is unbounded.

On the other hand, Marx~\cite{DBLP:journals/jacm/Marx13} showed that for any structure $\strucA$ holds $\subw(\strucA) = O(\adw(\strucA)^4)$. This implies that the adaptive width is bounded iff the submodular width is bounded.
However, Marx shows that there exist classes of structures of unbounded fractional hypertree-width and bounded adaptive width~\cite{DBLP:journals/mst/Marx11}.
It is open whether such results can be transferred to the path-width and tree-depth based measures.

Finally, for Theorem~\ref{thm:alpha-acyclic} we need to introduce the notion of $\alpha$-acyclicity. This is a well known notion in database theory with many equivalent characterisations, see \cite[Theorem 3.4]{DBLP:journals/jacm/BeeriFMY83}; we simply remark from the join tree characterisation it is immediate that a structure $\strucA$ is $\alpha$-acyclic iff it has fractional hypertree-width one. Since  $1 \leq \adw(\strucA) \leq \fhtw(\strucA)$ for all structures $\strucA$, it follows that also a structure is $\alpha$-acyclic iff it has adaptive width one.

\begin{table}[t]
	\centering
	\small
	\renewcommand{\arraystretch}{1.3}
	\setlength{\tabcolsep}{6pt}
	\begin{tabularx}{\textwidth}{c >{\centering\arraybackslash}X >{\centering\arraybackslash}X >{\centering\arraybackslash}X}
		\toprule
		\diagheader{$\mathcal{F}$}{$\mathcal{T}$}
		& \textbf{tree decompositions}
		& \textbf{path decompositions}
		& \textbf{inflationary tree decompositions} \\
		\midrule
		$|\cdot|$
		& \known{tree-width (+1)}{\cite{DBLP:journals/jal/RobertsonS86}}
		& \known{path-width (+1)}{\cite{DBLP:journals/jct/RobertsonS83}}
		& \known{tree-depth}{\cite{DBLP:journals/ejc/NesetrilM06}} \\
		$\rho^*$
		& \known{fractional hypertree-width}{\cite{DBLP:journals/talg/GroheM14}}
		& \newm{fractional hyperpath-width}
		& \newm{fractional hypertree-depth} \\
		$\classSUB$
		& \known{submodular width}{\cite{DBLP:journals/jacm/Marx13}}
		& \newm{submodular path-width}
		& \newm{submodular depth} \\
		$\classFIS$
		& \known{adaptive width}{\cite{DBLP:journals/mst/Marx11}}
		& \newm{adaptive path-width}
		& \newm{adaptive depth} \\
		\bottomrule
	\end{tabularx}
	\caption{The width measures we defined using the $f$-width of a graph over a class of tree decompositions. Shaded cells marked \textbf{new} are introduced in this paper; all other measures were defined in the cited works.}
	\label{tab:width-measures}
\end{table}

\paragraph*{Structures and Homomorphisms}

A (finite, relational) signature $\sigma$ is a finite set of relation symbols $R$ of arity $r \in \mathbb{N}$. A $\sigma$-structure $\strucA$ is a finite set $A$ along with a relation $R^{\strucA} \subseteq A^r$ for every relation symbol $R \in \sigma$ of arity $r$. The \emph{arity of $\strucA$} is the maximum arity of all relation symbols in $\sigma$. The \emph{size of $\strucA$} is the sum of all of its relations, we denote this by $\| \strucA \|:= \sum_{R \in \sigma} |R^{\strucA}|$. The hypergraph of a $\sigma$-structure  $\strucA$ is a hypergraph $\graphH(\strucA)$ with vertex set $A$ such that $e \subseteq A$ is an edge iff there is a tuple $\bar{e} \in R^{\strucA}$ for some $R \in \sigma$ such that $\makeset(\bar e) = e$. Henceforth, we only consider structures whose hypergraphs are connected, but all of our results also hold for disconnected hypergraphs.

 We apply all the width-measure defined above to structures, where the $\FDwidth{\mathcal{F}}{\mathcal{T}}$ of a structure is equal to the $\FDwidth{\mathcal{F}}{\mathcal{T}}$ of its hypergraph. We say that a class of structures $\graphclassA$ has \emph{bounded $\FDwidth{\mathcal{F}}{\mathcal{T}}$} if there is a constant $w$ such that $\FDwidth{\mathcal{F}}{\mathcal{T}}(\strucA)\leq w$ for  every $\strucA \in \graphclassA$. Similarly, we say that $\graphclassA$ has \emph{bounded arity} if there is a constant $r$ such that every $\strucA \in \graphclassA$ has arity at most $r$.

For $\sigma$-structure $\strucA$ and $\strucB$, we call a mapping $h\colon A \to B$ a \emph{homomorphism from $\strucA$ to $\strucB$} if it preserves every relation. Formally, this means that for every relation symbol $R \in \sigma$ of arity $r$ and every tuple $(a_1,\dots,a_r) \in R^{\strucA}$ it holds that
\[
\bigl(h(a_1),\dots,h(a_r)\bigr) \in R^{\strucB}.
\]
We denote the set of all homomorphisms $h\colon\strucA \to \strucB$ by $\Hom(\strucA,\strucB)$. From a database theory point of view, we can think of $\strucA$ as being a join query, $\strucB$ as being a database, and $\Hom(\strucA,\strucB)$ as being the query result. 
This correspondence can be made formal and has been well know for some time; thus in this paper we study succinct representations of $\Hom(\strucA,\strucB)$ as a proxy for studying succinct representations of query results.

	\section{Circuits For Representing Homomorphisms} \label{s:circuit-def-and-upper-bounds}

\label{sec:circuits}

In this section, we define (various subclasses of) {\ctc}s and explain how they can be used to represent sets of homomorphisms. 
We use the naming conventions of Amarilli and Capelli and mostly follow their presentation \cite{DBLP:journals/sigmod/AmarilliC24} (see also \cite{DBLP:conf/icdt/BerkholzV26}). The key idea is to consider circuits which have internal union and cartesian product gates, which allows us to factorise sets of homomorphisms.

To make this formal we first need some auxiliary definitions. Let $X,D$ be finite sets which we call the \emph{variables} and the \emph{domain} respectively. Then a $\{\cup, \times\}$-labelled DAG $C$ (over $(X,D)$) is a vertex labelled directed acyclic graph with a unique sink
with the following properties.
\begin{enumerate}
\item Every internal node has fan-in at least two and is labelled with either $\cup$ or $\times$, we call such nodes $\cup$-gates and $\times$-gates respectively. 
\item Every source is labelled with an expression of the form  $x \mapsto d$ for some $x \in X$ and $d\in D$, we call such nodes input gates.
\end{enumerate}

A directed edge of $C$ is called a \emph{wire}. Since the product $\times$ is only defined between functions on disjoint domains, we need to impose additional properties on $C$ in order to define a reasonable semantics.
Formally, for a vertex $g$ of $C$ we write $C_g$ to denote the \emph{sub-DAG of $C$ rooted at $g$}, that is the labelled subgraph of $C$ which contains a vertex $v$ of $C$ iff there is a directed path in $C$ from $v$ to $g$. We write $\var(C)$ for the set of $x \in X$ such that there is a gate of $C$ labelled with $x \mapsto d$ for some $d \in D$. Then for $g$ a gate of $C$ we write $\var(g):= \var(C_g)$, and $\varup(g) := \var(C) \setminus \var(C_g)$.

\begin{definition}
   Let $X, D$ be finite sets. A {\ctc} over $(X,D)$ is a $\{\cup, \times\}$-labelled DAG over $(X,D)$ with $\var(C) = X$ such that 
   \begin{enumerate}
    \item for every $\times$-gate $g$ in $C$ and distinct children $c_1, c_2$ of $g$ 
    we have $\var(c_1) \cap \var(c_2) = \emptyset$, and
    \item for every $\cup$-gate $g$ in $C$ and distinct children $c_1, c_2$ of $g$ we have $\var(c_1) = \var(c_2)$.
   \end{enumerate}
\end{definition}

\begin{figure}
	\centering
	\resizebox{\linewidth}{!}{
\begin{tikzpicture}
	[wire/.style={thick, ->, shorten <= 0.3mm, shorten >= 0.5mm},
	edge/.style={-stealth, shorten <= 0.3mm, shorten >= 0.5mm},
	inputgate/.style={inner sep=1pt,minimum size=1mm},
	gate/.style={draw,circle,inner sep=1pt,minimum size=1mm},
	vertex/.style={draw,circle,fill=black,inner sep=2pt,minimum size=1.5mm}]
	
	\node at (1,-0.5) {$\mathcal A$};
	\node at (3,-0.5) {$\mathcal B$};
	
	\node[vertex,label=right:$a_1$] (x2) at (1,1.2) {};
	\node[vertex,label=right:$a_2$] (x3) at (1,0) {};
	\draw[edge] (x2) -- (x3);
	
	\node[vertex,label=left:$b_1$] (a1) at (2.6,1.2) {};
	\node[vertex,label=left:$b_2$] (a2) at (2.6,0.6) {};
	\node[vertex,label=left:$b_3$] (a3) at (2.6,0) {};
	
	\node[vertex,label=right:$b_4$] (b1) at (3.4,1.2) {};
	\node[vertex,label=right:$b_5$] (b2) at (3.4,0.6) {};
	\node[vertex,label=right:$b_6$] (b3) at (3.4,0) {};
	
	\foreach \i in {a1,a2,a3}{\foreach \j in {b1,b2,b3}{\draw[edge] (\i) -- (\j);}}
	
	\begin{scope}[xshift=70pt, yshift=0pt]
		\node at (8.2,-0.5) {$\{\cup,\times\}$-Circuit of $\operatorname{Hom}(\mathcal A,\mathcal B)$};
		
		\node[inputgate] (2xa1) at (5.0,0) {\small$a_1\!\mapsto\! b_1$};
		\node[inputgate] (2xa2) at (6.2,0) {\small$a_1\!\mapsto\! b_2$};
		\node[inputgate] (2xa3) at (7.4,0) {\small$a_1\!\mapsto\! b_3$};
		\node[inputgate] (2ya1) at (9.0,0) {\small$a_2\!\mapsto\! b_4$};
		\node[inputgate] (2ya2) at (10.2,0) {\small$a_2\!\mapsto\! b_5$};
		\node[inputgate] (2ya3) at (11.4,0) {\small$a_2\!\mapsto\! b_6$};
		
		\node[gate] (2g1) at (6.2,0.6) {\small $\cup$};
		\draw[wire] (2xa1) -- (2g1);
		\draw[wire] (2xa2) -- (2g1);
		\draw[wire] (2xa3) -- (2g1);
		
		\node[gate] (2g2) at (10.77,0.6) {\small $\cup$};
		\draw[wire] (2ya2) -- (2g2);
		\draw[wire] (2ya3) -- (2g2);
		
		\node[gate] (2h1) at (7.7,1.22) {\small $\times$};
		\node[gate] (2h2) at (9.915,1.005) {\small $\times$};
		
		\draw[wire] (2g2) -- (2h2);
		\draw[wire] (2ya1) -- (2h1);
		\draw[wire] (2g1) -- (2h2);
		\draw[wire] (2g1) -- (2h1);
		
		\node[gate] (2g3) at (8.89,1.5) {\small $\cup$};
		\draw[wire] (2h1) -- (2g3);
		\draw[wire] (2h2) -- (2g3);
	\end{scope}
	
	\begin{scope}[xshift=-385pt, yshift=-80pt]
		\node at (16.2,-0.5) {$\{\cup,\times\}$-Formula of $\operatorname{Hom}(\mathcal A,\mathcal B)$};
		
		\node[inputgate] (xa1) at (13.0,0) {\small$a_1\!\mapsto\! b_1$};
		\node[inputgate] (xa2) at (14.2,0) {\small$a_1\!\mapsto\! b_2$};
		\node[inputgate] (xa3) at (15.4,0) {\small$a_1\!\mapsto\! b_3$};
		\node[gate] (g1) at (14.2,0.8) {\small $\cup$};
		
		\draw[wire] (xa1) -- (g1);
		\draw[wire] (xa2) -- (g1);
		\draw[wire] (xa3) -- (g1);
		
		\node[inputgate] (ya1) at (17.0,0) {\small$a_2\!\mapsto\! b_4$};
		\node[inputgate] (ya2) at (18.2,0) {\small$a_2\!\mapsto\! b_5$};
		\node[inputgate] (ya3) at (19.4,0) {\small$a_2\!\mapsto\! b_6$};
		\node[gate] (h1) at (18.2,0.8) {\small $\cup$};
		\node[gate] (gh) at (16.2,1.3) {\small $\times$};
		
		\draw[wire] (ya1) -- (h1);
		\draw[wire] (ya2) -- (h1);
		\draw[wire] (ya3) -- (h1);
		\draw[wire] (g1) -- (gh);
		\draw[wire] (h1) -- (gh);
	\end{scope}
	
	\begin{scope}[xshift=-385pt, yshift=-80pt]
		\node at (24.2,-0.5) {$\{\cup,\mathsf{dec}\}$-Circuit of $\operatorname{Hom}(\mathcal A,\mathcal B)$};
		
		\node[inputgate] (1xa1) at (21.0,0) {\small$a_1\!\mapsto\! b_1$};
		\node[inputgate] (1xa2) at (22.2,0) {\small$a_1\!\mapsto\! b_2$};
		\node[inputgate] (1xa3) at (23.4,0) {\small$a_1\!\mapsto\! b_3$};
		
		\node[inputgate] (1ya1) at (25.0,0) {\small$a_2\!\mapsto\! b_4$};
		\node[inputgate] (1ya2) at (26.2,0) {\small$a_2\!\mapsto\! b_5$};
		\node[inputgate] (1ya3) at (27.4,0) {\small$a_2\!\mapsto\! b_6$};
		
		\node[gate] (1g1) at (22.2,0.6) {\small $\cup$};
		
		\draw[wire] (1xa1) -- (1g1);
		\draw[wire] (1xa2) -- (1g1);
		\draw[wire] (1xa3) -- (1g1);
		
		\node[gate] (1h1) at (23.2,1.2) {\small $\times$};
		\node[gate] (1h2) at (24.484,1) {\small $\times$};
		\node[gate] (1h3) at (25.984,0.784) {\small $\times$};
		
		\draw[wire] (1ya1) -- (1h1);
		\draw[wire] (1ya2) -- (1h2);
		\draw[wire] (1ya3) -- (1h3);
		
		\draw[wire] (1g1) -- (1h1);
		\draw[wire] (1g1) -- (1h2);
		\draw[wire] (1g1) -- (1h3);
		
		\node[gate] (1g2) at (24.155,1.59) {\small $\cup$};
		\draw[wire] (1h1) -- (1g2);
		\draw[wire] (1h2) -- (1g2);
		\draw[wire] (1h3) -- (1g2);
	\end{scope}
	\end{tikzpicture}
}
	\caption{A {\ctc}, {\ctf} and {\cdecc} computing $\Hom(\strucA, \strucB)$.}
	\label{fig:example-circ}
\end{figure}

See \cref{fig:example-circ} for an example. The semantics are as expected: a {\ctc} computes a set of functions from $X \to D$ bottom up by taking unions at $\cup$-gates and cartesian products at $\times$-gates.
Formally, we define for each gate $g$ of $C$ a set of mappings $S(g)$ as follows:
\[
S(g) := \begin{cases}
\{x \mapsto d\} & g \textit{ is an input gate labelled with } x \mapsto d. \\
S(g_1) \times S(g_2) \times \dots \times S(g_{\ell}) & g \textit{ is a $\times$-gate with children } g_1, g_2, \dots, g_{\ell}. \\
S(g_1) \cup S(g_2) \cup \dots \cup S(g_{\ell})  & g \textit{ is a $\cup$-gate with children } g_1, g_2, \dots, g_{\ell}.
\end{cases}
\]
Note that the $\times$-gate case is well-defined by (1). Moreover, by (2) we obtain that every function in $S(g)$ has domain $\var(g)$. We write $S(C):= S(s)$ where $s$ is the unique sink of $C$ and say that $C$ \emph{computes} or \emph{represents} $S(C)$.
We will be interested in the size $|C|$ of a {\ctc} $C$ computing certain functions $S(C)$, where $|C|$ is the number of gates plus the number of wires.

\paragraph*{\texorpdfstring{Representing Homomorphisms by {\Ctc s}}{Representing Homomorphisms by Union-Product Circuits}}
For the rest of the paper, we will be interested in {\ctc s} representing the set of all homomorphisms $\Hom(\strucA, \strucB)$ between two structures $\strucA$ and $\strucB$.
Note that this is possible for any pair of structures: for instance, we can use the
\textit{flat representation of $\Hom(\strucA, \strucB)$} which is the circuit that just lists out all the homomorphisms via $\times$-gates and applies one big union to them:
\[
\bigcup_{h \in \Hom(\strucA, \strucB)} \left( \bigtimes_{x \in A} x \mapsto h(x) \right).
\] 
It has size $1 + |\Hom(\strucA, \strucB)|\cdot (2 |V(\strucA)| + 2)$. We will soon see that we can often obtain much smaller circuits computing $\Hom(\strucA, \strucB)$.

\subsection{\texorpdfstring{Subclasses of {\Ctc}s}{Subclasses of Union-Product Circuits}}
The reason we represent sets of homomorphisms (or equivalently, answers to join queries) as {\ctc}s is that these circuits are useful algorithmically. For example, we may be able to use them to efficiently count the number of homomorphisms, or to enumerate them efficiently. 
Exactly, how algorithmically powerful our circuit is depends on its properties. For that reason it makes sense to study subclasses of {\ctc}s. The idea is that by imposing more properties, we can improve the algorithmic tractability. However, this may come at a price in terms of succinctness. A key aim is to understand this trade-off.
We refer the reader to our introduction and to the survey~\cite{DBLP:journals/sigmod/AmarilliC24} for motivation and details on the algorithmic tractability of these classes.
There are two main important notions for us: that of a decision gate and that of a formula.

 Firstly, a $\cup$-gate $g$ of $C$ a {\ctc} is a \emph{decision gate (or $\dec$-gate)} if $g$ implements a case distinction on the value of a variable $x \in \var(g)$. Formally, $g$ is a $\dec$-gate if there exists $D' \subseteq D$ such that $C_g$ is of the form 
 \[
 \bigcup_{d \in D'} \set{x \mapsto d} \times C(d)
 \]
 where each $C(d)$ is a {\ctc}. A decision gate necessarily computes a disjoint union, since the outputs of distinct children always disagree on the value assigned to $x$.
 We say that a $\times$-gate $g$ \emph{only occurs within a decision gadget}, if every parent of $g$ is a decision gate.
 Then we define:
 \begin{itemize}
  \item a $\{\dec, \times\}$-circuit to be a {\ctc} where every $\cup$-gate is a $\dec$-gate,
  \item a $\{\dec\}$-circuit to be a $\{\dec, \times\}$-circuit where every $\times$-gate only occurs within a decision gadget, and
  \item a $\{\cup,\dec\}$-circuit to be a {\ctc} where every $\times$-gate only occurs within a decision gadget.
 \end{itemize}

 The $\{\dec\}$-circuits are just a circuit formulation of read-once branching programs. Similarly, $\{\cup, \dec\}$-circuits correspond exactly to non-deterministic read-once branching programs. In the rest of the paper, we use our `circuit' names and notation so that we can take a more unified view on representation formats. The fact we can take such a view is an
 advantage of this framework.

 Secondly, a {\ctc} is a formula if every gate has at most one parent (i.e. at most one out-edge). In other words, the  graph underlying the circuit is a (directed) tree. This is intuitively a model of computation without access to a cache: if we want to re-use a sub-circuit we have to make a fresh copy of it. A {\ctf} is a {\ctc} that is a formula. In prior work (and our introduction) this is called a \emph{f-representation} \cite{DBLP:conf/icdt/OlteanuZ12}. We similarly apply this formula property to the other circuit classes we have defined and so e.g. speak of $\{\cup, \dec\}$-formulas.

 We end this section by mentioning one further property: \emph{structuredness}. Recall that in a {\ctc} whenever we have a $\times$-gate $g$ then $\setcond{\var(c)}{c \text{ is a child of } g}$, is a partition of $\var(g)$. However, in general this partition  may vary arbitrarily throughout the circuit. Informally, a {\ctc} is structured if this is done in a uniform way throughout the circuit. We omit a formal definition and refer the reader to \cite{DBLP:conf/aaai/PipatsrisawatD08}.
  For our purposes it is enough to say that algorithms constructing a {\ctc} from a single tree-decomposition yield structured circuits.

\subsection{Formalising the Problem}

In this paper, we study the question: for what queries can we always compute a (specific type of) {\ctc} representing the query answer? Here always means with respect to any database. So let $\graphclassA$ be a set of structures (the queries) and let $\circ_1, \circ_2 \in \set{\times, \cup, \dec}$. Then we define: 

\par\addvspace{.5\baselineskip}
\noindent\hfill
\problemhalf{$\set{\circ_1,\circ_2}$-$\Hom(\graphclassA)$}
{$\strucA \in \graphclassA$ and another structure $\strucB$ }{
  Compute a $\set{\circ_1,\circ_2}$-circuit representing $\Hom(\strucA, \strucB)$}
\hfill
\problemhalf{$f$-$\set{\circ_1,\circ_2}$-$\Hom(\graphclassA)$}
{$\strucA \in \graphclassA$ and another structure $\strucB$ }{
  Compute a $\set{\circ_1,\circ_2}$-formula representing $\Hom(\strucA, \strucB)$}
\hfill\null
\par\addvspace{.5\baselineskip}

 We study when these problems are 
 fixed-parameter tractable parametrised by $\|\strucA\|$. That is for what classes $\graphclassA$ do we have a running time of the form $f(\|\strucA\|) \cdot \poly(\|\strucB\|)$, for some computable function $f$. If we have such an algorithm, then we say the problem is FPT solvable. This is a reasonable notion of tractability, since we are thinking of $\strucA$ as a small query and $\strucB$ as a large database.  Note that this is a slightly more demanding notion than being polynomial with respect to classical data-complexity, although our results also hold for this notion of tractability.

\section{Upper Bounds} \label{ss:known-bounds}
  
In this section, we recall and adapt known upper bounds for our problems. The starting point for this area is the work on factorised databases by Olteanu and Z{\'{a}}vodn{\'{y}}.

\begin{theorem}[{\cite{DBLP:journals/tods/OlteanuZ15}}] \label{thm:single-decomp-up}
If $\graphclassA$ has bounded fractional hypertree-width then $\{\dec,  \times\}$-$\Hom(\graphclassA)$ is polynomial time solvable. More precisely, given structures $\strucA, \strucB$ and a tree-decomposition of $\strucA$ of fractional hypertree-width $w$, we can construct a structured $\{\dec,  \times\}$-circuit representing $\Hom(\strucA, \strucB)$ of size $O(\|\strucA\|^2 \|\strucB\|^{w} )$ in time $O(\poly(\|\strucA\|) \|\strucB\|^{w} \log(\|B\|))$.
\end{theorem}

This yields a polynomial time algorithm, since we can efficiently approximate fractional hypertree-width~\cite{DBLP:journals/talg/Marx10,DBLP:conf/focs/KorchemnaL0S024}.
It is easy to get upper bounds on other circuits by running the algorithm from Theorem~\ref{thm:single-decomp-up} on restricted forms of tree-decompositions. To allow a reader to verify this claim we now present the algorithm of Olteanu and Z{\'{a}}vodn{\'{y}}.

\begin{algorithm}
	\caption{Computing a {\ctc} of $\Hom(\strucA,\strucB)$ given a 
		tree-decomposition of $\strucA$.}
	\label{alg:hom-circuit}
	\begin{algorithmic}[1]
		\Input Relational structures $\strucA,\strucB$ and a rooted 
		tree-decomposition $(T,\beta)$ of $\strucA$ with root $r$.
		\For{$t \in V(T)$} 
		\State compute $H_t:= \Hom(\strucA^t, \strucB^t)$ via a WCOJ algorithm
		\EndFor
		\Procedure{Rep}{$\strucA,\strucB,T,t,f$}
		\Statex \quad $\triangleright$ $f\colon\beta^\uparrow(t)\to B$
		assigns values to already bound elements.
		\State $H \leftarrow \{h \in H_t
		\mid h\restrict_{\beta^\uparrow(t)} = f\}$
		\For{$h \in H$}
		\For{each child $c$ of $t$}
		\State $f_c \leftarrow h\restrict_{\beta^\uparrow(c)}$
		\State $C_c \leftarrow$ 
		\Call{Rep}{$\strucA,\strucB,T,c,f_c$}
		\EndFor
		\State $C_h \leftarrow
		\bigtimes_{x\in\beta(t)\setminus\beta^\uparrow(t)}
		\{x\mapsto h(x)\}
		\times
		\bigtimes_{c\text{ child of }t} C_c$
		\EndFor
		\State \Return $\bigcup_{h\in H} C_h$
		\EndProcedure
		\State \Return \Call{Rep}{$\strucA,\strucB,T,r,\emptyset$}
	\end{algorithmic}
\end{algorithm}

\begin{proof}[Proof sketch of Theorem~\ref{thm:single-decomp-up}]
	This is possible by a relatively simple dynamic programming algorithm on a
	tree-decomposition $(T,\beta)$ of $\strucA$, which we give a
	bare-bones version of in Algorithm~\ref{alg:hom-circuit}, see \cite{DBLP:journals/tods/OlteanuZ15} for more details.  
	The idea is to go top down in the tree-decomposition, first looking at all the possible images of the root bag, then looking at all possibles ways this could be extended to the child bags and so on. It is conceptually very similar to the well-known Yannakakis algorithm~\cite{DBLP:conf/vldb/Yannakakis81}.
	We now give more details.
	
	First we need to explain the notation. For a non-root node $t$
	of $T$, define $\beta^\uparrow(t)$ to be those elements in the
	bag $\beta(t)$ occurring in $\beta(p)$ for the unique parent
	$p$ of $t$. For the root node $r$ of $T$, we define
	$\beta^\uparrow(r) = \emptyset$ for convenience. Recall that
	$T_t$ denotes the subtree of $T$ rooted at $t$ and define
	$\beta(T_t)$ to be the union of all $\beta(v)$ for $v$ in $T_t$.
	Moreover, $H_t$ is defined to include all possible restrictions
	of homomorphisms to the bag $\beta(t)$. Formally, we define
	structures $\strucA^t$ and $\strucB^t$ with universes $\beta(t)$
	and $B$, respectively. For every relation symbol $R$ and every
	tuple $\bar a \in R^{\strucA}$, let $I$ be the set of coordinates
	$i$ such that $a_i \in \beta(t)$. If $I \neq \emptyset$, we
	introduce a fresh relation symbol $R_{\bar a}$ of arity $|I|$
	and define
	\[
	R_{\bar a}^{\strucA^t} := \{\pi_I(\bar a)\},
	\qquad
	R_{\bar a}^{\strucB^t} := \pi_I(R^{\strucB}),
	\]
	where $\pi_I$ denotes projection onto the coordinates in $I$.
	We then define $H_t := \Hom(\strucA^t,\strucB^t)$. 
	
	The procedure \Call{Rep}{$\strucA,\strucB,T,t,f$} takes as input
	the structures $\strucA,\strucB$, the tree-decomposition
	$(T,\beta)$ of $\strucA$, a node $t$ of $T$ and a function
	$f \colon \beta^\uparrow(t) \to B$. Intuitively, $f$ specifies
	the assignment to elements of $\beta(t)$ already determined by
	previous calls of the procedure. Then
	\Call{Rep}{$\strucA,\strucB,T,t,f$} yields a {\ctc} representing
	the projection to $\beta(T_t) \setminus \beta^\uparrow(t)$ of
	all functions $g \colon \beta(T_t) \to B$ which agree with $f$
	on $\beta^\uparrow(t)$ and satisfy $g\restrict_{\beta(v)} \in H_v$ for
	every node $v$ of $T_t$. This is easy to see if $t$ is a leaf
	and then the general case follows by a simple bottom-up
	induction on $(T,\beta)$. Note that the $\times$-gates introduced
	by the procedure are necessarily decomposable, since the
	connectedness condition of the tree-decomposition ensures that
	the sets $\beta(t) \setminus \beta^\uparrow(t)$ and
	$\beta(T_c) \setminus \beta^\uparrow(c)$, for children $c$ of $t$,
	are pairwise disjoint. Moreover, the $\cup$-gates are deterministic,
	since any two distinct $h,h' \in H$ agree on $\beta^\uparrow(t)$
	and hence disagree on some element of
	$\beta(t) \setminus \beta^\uparrow(t)$.
	
	Therefore, calling
	\Call{Rep}{$\strucA,\strucB,T,r,\emptyset$} yields a {\ctc}
	computing $\Hom(\strucA,\strucB)$, since every tuple of
	$\strucA$ is fully contained in some bag of the
	tree-decomposition. To see how to achieve the time bounds of
	Theorem~\ref{thm:single-decomp-up}, we need to fill in some
	details, since Algorithm~\ref{alg:hom-circuit} is only a sketch.
	
	Firstly, in line 2, before any recursive calls we compute
	$H_t := \Hom(\strucA^t,\strucB^t)$ for all nodes $t$ of our
	tree-decomposition. Observe that 
	$\fec(\strucA^t) = \fec(\beta(t))$.
	Moreover, each relation of $\strucB^t$ contains at most
	$|\strucB|$ tuples. Thus, using a WCOJ algorithm, each set $H_t$
	can be computed in time
	$O(\poly(|\strucA|) \cdot |\strucB|^{\fec(\beta(t))})$, even accounting for the time needed to construct $\strucA^t$ and
	$\strucB^t$ \cite{DBLP:journals/jacm/NgoPRR18}. By indexing each $H_t$ according to the restriction
	of its elements to $\beta^\uparrow(t)$, it is then easy to
	obtain the set $H$ needed in each recursive call.
	
	Secondly, in the course of our algorithm we might make the same
	recursive call multiple times. To avoid this we maintain a cache
	of all our previous calls. Then if we are meant to call
	\Call{Rep}{$\strucA,\strucB,T,c,f_c$} on some instance in our
	cache, we instead re-use the already computed sub-circuit.
	It is this which means that in general we compute a {\ctc}
	rather than a {\ctf}.
	
	For the runtime, observe that each non-cached recursive call
	is uniquely determined by a node $t$ of $T$ and a function
	$f \colon \beta^\uparrow(t) \to B$. In particular, each
	$h \in H_t$ is processed in at most one non-cached call, namely
	the one corresponding to $f = h\restrict_{\beta^\uparrow(t)}$. This call adds  $O(|\beta(t)| + \deg_T(t))$ gates and wires to the circuit (line 9). Moreover, this then generates exactly one recursive call for each child of $t$. Hence, the total number
	of recursive calls, (including those answered from the cache)
	and those for which $H = \emptyset$, is $O(\sum_{t \in V(T)} |H_t|)$, since we may assume w.l.o.g. that $T$ has bounded degree. 
	Since $|H_t| \leq |\strucB|^{\fec(\beta(t))}$, we obtain a {\ctc} computing $\Hom(\strucA, \strucB)$ of size
	$O\left(
	\sum_{t \in V(T)}
	|\strucB|^{\fec(\beta(t))} \right)$
	Since by definition $\fec(\beta(t))$ is at most the fractional hypertree-width of $T$, for every $t \in V(T)$, from this it is easy to obtain the size and time bounds.
	
	Finally, we get a $\set{\dec,\times}$-circuit, by changing the implementation of the union on line 10. The point is that for $h \neq h' \in H$ we have that there is some $x \in \beta(t) \setminus \beta^{\uparrow}(t)$ such that $h(x) \neq  h'(x)$. Therefore, we can then decide one after another on all the values of elements in $\beta(t) \setminus \beta^{\uparrow}(t)$ instead of taking one big union in line 10. 
\end{proof}

By feeding tree-decompositions of particular forms into Algorithm~\ref{alg:hom-circuit} we can obtain the following corollaries.

\begin{corollary} \label{cor:single-ub}
	Let $\graphclassA$ have bounded fractional hyperpath-width (resp.\ fractional hypertree-depth). Then $\{\dec\}$-$\Hom(\graphclassA)$ (resp.\ $f$-$\{\dec,\times\}$-$\Hom(\graphclassA)$) is polynomial time solvable. Given $\strucA,\strucB$ and a tree-decomposition of $\strucA$ of fractional hyperpath-width (resp.\ fractional hypertree-depth) $w$, we obtain a structured $\{\dec\}$-circuit (resp.\ $\{\dec,\times\}$-formula) for $\Hom(\strucA,\strucB)$ with the size and time bounds of Theorem~\ref{thm:single-decomp-up}.
\end{corollary}

\begin{proof}
	If $\graphclassA$ has bounded hyperpath-width there is a constant $w$ such that every $\strucA \in \graphclassA$ has a path-decomposition $T$ of $\strucA$
	of fractional hypertree-width $w$. Given another structure $\strucB$ we run the $\{\dec,\times\}$-circuit version of Algorithm~\ref{alg:hom-circuit} on $\strucA, \strucB, T$.
	Note that the only time a $\times$-gate is added in the algorithm is in line 9. Since $T$ is a path decomposition each node $t$ has at most one child $c$, so in line 9 we set 
	\[
	C_h \leftarrow
	\bigtimes_{x\in\beta(t)\setminus\beta^\uparrow(t)}
	\{x\mapsto h(x)\}
	\times
	C_c.
	\]
	It follows that $\times$-gates only occur in decision gadgets (see line 10)
	and so we indeed obtain a $\set{\dec}$-circuit.

	Now if $\graphclassA$ has bounded hypertree-depth there is a constant $w$ such that every $\strucA \in \graphclassA$ has a monotone tree-decomposition $T$ of $\strucA$
	of fractional hypertree-width $w$. Given another structure $\strucB$ we run the $\{\dec,\times\}$-circuit version of Algorithm~\ref{alg:hom-circuit} on $\strucA, \strucB, T$.
	Then it is enough to argue that we never use the cache, i.e. that every recursive call is different. This follows as by the definition of a monotone tree decomposition we have that $\beta^{\uparrow}(t) = \beta(c)$, whenever $c$ is a child of $t$.
	\end{proof}

It turns out that $\{\cup,  \times\}$-$\Hom(\graphclassA)$ is FPT solvable for some classes of unbounded fractional hypertree-width. The key idea is to use multiple tree-decompositions in the algorithm. To be a bit more exact, we decompose $\Hom(\strucA, \strucB)$ into a union of homomorphisms from structures with fractional hypertree-width one. This idea was first carried out by Marx~\cite{DBLP:journals/jacm/Marx13} and has been refined and generalised in many follow up works see for example \cite{DBLP:conf/mfcs/BerkholzS19,DBLP:journals/pacmmod/KhamisC26,DBLP:journals/pacmmod/KhamisHS25}. In particular, the state-of-the-art PANDA algorithm of Khamis, Ngo and Suciu yields the following \cite{DBLP:conf/pods/Khamis0S17,{DBLP:journals/pacmmod/KhamisC26}}.\footnote{Note that the PANDA algorithm, as normally conceived, does not concern {\ctc}s. Instead it is an algorithm for computing the answer to a join query. But it is easy to adapt their algorithm. We outline this below.}

\begin{theorem}[\cite{DBLP:journals/pacmmod/KhamisC26}] \label{thm:multi-decomp-ub} 
  If $\graphclassA$ has bounded submodular width then $\{\cup,  \times\}$-$\Hom(\graphclassA)$ is FPT solvable. More precisely, for every $\epsilon >0$ and structures $\strucA, \strucB$ we can construct a {\ctc} computing $\Hom(\strucA, \strucB)$ of size $f(\|\strucA\|) \cdot \|\strucB\|^{\subw(\strucA) + \epsilon}$ in time $g(\|\strucA\|) \cdot \|\strucB\|^{\subw(\strucA) + \epsilon}$, where $f,g$ are computable functions.
\end{theorem}

In order to adapt the theorem to submodular path-width and submodular depth, we need a basic understanding of how the proof works. The full algorithm of Theorem~\ref{thm:multi-decomp-ub} is quite involved, but the crucial point for us is formalised in the following technical lemma, which is shown in the proof of \cite[Theorem~6.5]{DBLP:journals/theoretics/KhamisNS25}; we translate it into the language of homomorphisms.

\begin{lemma} \label{lem:submod-split-full-version}
	Let $\strucA,\strucB$ be relational structures and let $w := \subw(\strucA)$. Then for every $\varepsilon >0$, there exist computable functions $f$ and $g$, such that we can in time $f(|\strucA|) \cdot |\strucB|^{w + \varepsilon}$, compute a sequence of pairs of relational structures $(\strucA_i,\strucB_i)_{i\in [g(|\strucA|)]}$ such that 
	\[
	\Hom(\strucA,\strucB)
	= \bigcup_{i\in [g(|\strucA|)]}\Hom(\strucA_i,\strucB_i),
	\]
	and $\fhtw(\strucA_i) = 1$
	for all $i$. Moreover, each $\strucA_i$ has size bounded by a computable function of $|\strucA|$.
\end{lemma}

With this lemma in hand it is easy to prove Theorem~\ref{thm:multi-decomp-ub}. Given two structures $\strucA, \strucB$ we first construct the sequence $(\strucA_i,\strucB_i)_{i\in [g(|\strucA|)]}$ using the lemma.  Observe that by the time bound the total size of all the $\strucB_i$ structures is at most $f(|\strucA|) \cdot |\strucB|^{w + \varepsilon}$.
We compute a {\ctc} computing $\Hom(\strucA_i, \strucB_i)$ via Algorithm~\ref{alg:hom-circuit} and take the union of all the resulting circuits. This gives a {\ctc} computing $\Hom(\strucA, \strucB)$ of size $h(|\strucA|) \cdot \sum_{i \in g(|\strucA|)} |\strucB_i|$ for some computable function $h$ and applying the size bound on the $\strucB_i$ Theorem~\ref{thm:multi-decomp-ub}. 

To obtain a similar algorithm for restricted circuit classes we need to restrict the class of tree-decompositions available in Lemma~\ref{lem:submod-split-full-version}. Currently, the lemma says that for each of the pairs $(\strucA_i, \strucB_i)$ there is a tree-decomposition of $\strucA_i$ of fractional hypertree-width one. By essentially the same proof one can also obtain this for a restricted class of tree-decompositions, by also appropriately updating the width notion to only consider such tree-decompositions. This has been explicitly done for free-connex tree decompositions, see  \cite[Section~8]{DBLP:journals/corr/Khamis0S16} which is the full version of \cite{DBLP:conf/pods/Khamis0S17}. Nothing there depends on the specific class of tree-decompositions considered, so we obtain the following easy generalisation of Lemma~\ref{lem:submod-split-full-version}.

\begin{lemma}
	Let $\strucA,\strucB$ be relational structures and let $\mathcal{T}$ be a class of tree-decompositions. Let
	$w:= \Fwidth{(\mathsf{SUB}(\strucA), \mathcal{T})}(\strucA)$.
	Then for every $\varepsilon >0$, there exist computable functions $f$ and $g$, such that we can in time $f(|\strucA|) \cdot |\strucB|^{w + \varepsilon}$, compute a sequence of pairs of relational structures $(\strucA_i,\strucB_i)_{i\in [g(|\strucA|)]}$ such that 
	\[
	\Hom(\strucA,\strucB)
	= \bigcup_{i\in [g(|\strucA|)]}\Hom(\strucA_i,\strucB_i),
	\]
	and for all $\strucA_i$ there is a tree-decomposition from $\mathcal{T}$ of $\strucA_i$ fractional hypertree-width one. Moreover, each $\strucA_i$ has size bounded by a computable function of $|\strucA|$.
\end{lemma}

Applying this first with $\mathcal{T}$ set to be the class of all path-decompositions, and second with $\mathcal{T}$ set to be the set of all child monotone tree-decompositions we obtain the following upper bounds.

\begin{corollary} \label{cor:apw-ub}
  Let $\graphclassA$ be a class of structures of bounded submodular path-width. Then $\set{\cup, \dec}$-$\Hom(\graphclassA)$ is FPT solvable. More precisely, for all constants $\epsilon >0$ and structures $\strucA, \strucB$ we can construct a {\cdecc} computing $\Hom(\strucA, \strucB)$ of size $f(\|\strucA\|) \cdot \|\strucB\|^{\subpw(\strucA) + \epsilon}$ in time $g(\|\strucA\|) \cdot \|\strucB\|^{\subpw(\strucA) + \epsilon}$, where $f,g$ are computable functions.
\end{corollary}

\begin{corollary} \label{cor:atd-ub}
  Let $\graphclassA$ be a class of structures of bounded submodular tree-depth. Then $f$-$\set{\cup, \times}$-$\Hom(\graphclassA)$ is FPT solvable. More precisely, for all constants $\epsilon >0$ and structures $\strucA, \strucB$ we can construct a {\ctf} computing $\Hom(\strucA, \strucB)$ of size $f(\|\strucA\|) \cdot \|\strucB\|^{\subd(\strucA) + \epsilon}$ in time $g(\|\strucA\|) \cdot \|\strucB\|^{\subd(\strucA) + \epsilon}$, where $f,g$ are computable functions.
\end{corollary}

\begin{remark}
	While for the single tree-decomposition algorithms we can always replace all $\cup$-gates with $\dec$-gates it is unclear how to do this for the multi tree-decompositions algorithms. This is because the produced circuits always have a union gate as the output gate which in general will not be deterministic. Indeed, showing that we could instead use only decision gates would imply that we can always count the answers from a query of bounded submodular width, resolving a major open problem. Moreover, the algorithms considered in this section do not run in polynomial time. It is another major open question to give a polynomial time algorithm which answers join queries from a class of unbounded fractional hypertree-width (or to show that such an algorithm is impossible).  
\end{remark}

\section{Lower Bounds and Main Result Statements} \label{sec:main-results}

While the upper bounds of the previous section are easy to obtain from existing work, our main technical contribution are our lower bounds. In this section, we state our main lower bounds and discuss there consequences. The rest of the paper is then dedicated to proving these results.
Recall that $\|\strucB\|$ denotes the size of $\strucB$ and that $\tilde\Omega$ hides polylogarithmic factors.

\begin{theorem} \label{thm:main-lb}
  Let $\strucA$ be a structure. Then there exist arbitrarily large structures $\strucB$ such that:
  \begin{enumerate}
    \item \label{item:lb-ctc} every {\ctc} computing $\Hom(\strucA,\strucB)$ has size $\tilde\Omega(\|\strucB\|^{\adw(\strucA)})$,
    \item \label{item:lb-cdecc} every {\cdecc} computing $\Hom(\strucA,\strucB)$ has size $\tilde\Omega(\|\strucB\|^{\adpw(\strucA)})$, and
    \item \label{item:lb-ctf} every {\ctf} computing $\Hom(\strucA,\strucB)$ has size $\tilde\Omega(\|\strucB\|^{\add(\strucA)})$.
  \end{enumerate}
\end{theorem}

Combining Theorem~\ref{thm:main-lb} with the upper bounds of the previous section yields the following.

\begin{corollary} \label{cor:main-fpt}
  Let $\graphclassA$ be a class of structures.
  \begin{enumerate}
    \item $\{\cup,\times\}$-$\Hom(\graphclassA)$ is FPT solvable iff  $\graphclassA$ has bounded submodular width.
    \item If $\graphclassA$ has bounded submodular path-width then $\{\cup,\dec\}$-$\Hom(\graphclassA)$ is FPT solvable, and if $\graphclassA$ has unbounded adaptive path-width then it is not.
    \item If $\graphclassA$ has bounded submodular depth then $f$-$\{\cup,\times\}$-$\Hom(\graphclassA)$ is FPT solvable, and if $\graphclassA$ has unbounded adaptive depth then it is not.
  \end{enumerate}
\end{corollary}

Note that (1) is already known from previous work~\cite{DBLP:conf/icdt/BerkholzV26}; we state it for completeness.
It follows since $\graphclassA$ has bounded adaptive width iff it has bounded submodular width. If the analogous statements were proven for the path and depth variants then (2) and (3) would become dichotomies.
Moreover, in the bounded arity case $\graphclassA$ has bounded submodular path-width (depth) iff it has bounded adaptive path-width (depth) iff it has bounded path-width (tree-depth), see \cref{sec:prelims}. Therefore we obtain the following dichotomy theorems.

\begin{corollary} \label{cor:main-bounded-arity}
	For a class $\graphclassA$ of structures of bounded arity the following are equivalent:
  \begin{enumerate}
    \item $\graphclassA$ has bounded path-width (resp.\ tree-depth),
    \item $\{\cup,\dec\}$-$\Hom(\graphclassA)$ (resp.\ $f$-$\{\cup,\times\}$-$\Hom(\graphclassA)$) is FPT solvable,
    \item $\{\dec\}$-$\Hom(\graphclassA)$ (resp.\ $f$-$\{\dec,\times\}$-$\Hom(\graphclassA)$) is solvable in polynomial time.
  \end{enumerate}
\end{corollary}
\begin{proof}
	If every relation has arity at most $r$, then the map $x \mapsto 1/r$ is a fractional independent set. Every path-decomposition of $\strucA$ has a bag of size at least $\pw(\strucA)+1$, so $\adpw(\strucA) \ge (\pw(\strucA)+1)/r$, and the $\tilde\Omega\big(\|\strucB\|^{(\pw(\strucA)+1)/r}\big)$ follows from Theorem~\ref{thm:main-lb}.
	Therefore, it $\graphclassA$ has unbounded path-width then $\{\cup,\dec\}$-$\Hom(\graphclassA)$ is not FPT solvable, which certainly implies that $\{\dec\}$-$\Hom(\graphclassA)$ is not polynomial time solvable. 
	On the other hand, if $\graphclassA$ has bounded path-width then $\{\dec\}$-$\Hom(\graphclassA)$ is polynomial time solvable by Corollary~\ref{cor:single-ub} and as classes of bounded arity has bounded fractional hyperpath-width iff they have bounded path-width (see~\cref{sec:prelims}). 
	
	By a very similar proof we also obtain the results for tree-depth.
\end{proof}

Observe that Corollary~\ref{cor:main-bounded-arity} implies Theorem~\ref{thm:intro-pathwidth}. Moreover, the above equivalences between (2) and (3), shows that the algorithms of Corollary~\ref{cor:single-ub} is essentially optimal and cannot be improved even if we allow a more powerful circuit class. 

Finally, observe that our lower-bounds are more fine-grained than previous work. This allows us to gain a complete picture of the important linear time setting. As one important example, Theorem~\ref{thm:alpha-acyclic} follows directly from Theorem~\ref{thm:main-lb}(1) and Theorem~\ref{thm:single-decomp-up} as a query is $\alpha$-acyclic iff it has fractional hypertree-width one iff it has adaptive width one (see \cref{sec:prelims}).

	\section{Techniques for Lower Bounds} \label{s:lower-bound-technique}

\label{sec:main-tech}

The rest of this paper is dedicated to proving Theorem~\ref{thm:main-lb}. In this section, we explain our main ideas in the simplified setting where $\graphclassA$ is a class of graphs; this allows us to introduce our key ideas in a digestible way. Concretely, we first prove the following lower bound.

\begin{theorem} \label{thm:lb-treewidth-graph}
	Let $\graphG$ be a graph of tree-width $w$. Then there exists arbitrarily large graphs $\graphH$ with $m$ edges such that any {\ctc} computing $\Hom(\graphG, \graphH)$ has size at least $m^{(w+1)/2}/\log^{w+1}(m)$.
\end{theorem}

Therefore, if $\graphclassA$ contains a graph $\graphG$ of tree-width $w$ then there are instances $(\graphG, \graphH)$ of \ucp{\graphclassA} where any solution has size at least $m^{(w+1)/2}/\log^{w+1}(m)$; thus any algorithm solving \ucp{\graphclassA} 
must have at least this runtime since it has to write down a solution. On the other hand, let $\mathfrak{K} = \setcond{\graphK_k}{k \in \N}$, where $\graphK_k$ is the clique on $k$-vertices. 
Then $\tw(\graphK_k) = k-1$ and $\fhtw(\graphK_k) = k/2$. Therefore, by Theorem~\ref{thm:multi-decomp-ub} we can solve \ucp{\mathfrak{K}} in time 
$\poly(\|\strucA\|) \cdot \|\strucB\|^{(\tw(\strucA)+1)/2} \cdot \log(\|\strucB\|)$. Thus the dependence on the tree-width in Theorem~\ref{thm:multi-decomp-ub} cannot be improved, even if we move to a much more powerful circuit class.

Our techniques for proving such lower bounds build on previous work in this area, especially~\cite{DBLP:conf/icalp/BerkholzV23,DBLP:conf/icdt/BerkholzV26}. What enables us to achieve -- in contrast to prior work -- essentially tight lower bounds is a fundamental new idea for analysing circuit size: a connection to \emph{pursuit-evasion games}. Moreover, with this connection in hand we are also able to apply our techniques to other circuit classes.

The first step to proving Theorem~\ref{thm:lb-treewidth-graph} is to choose for each graph $\graphG$ a (family of) hard right-hand-side graphs $\graphH$. From prior work, we know that a good choice is to choose $\graphH$ to be a random graph.
A key idea of Berkholz and Vinall-Smeeth \cite{DBLP:conf/icdt/BerkholzV26} is that the fundamental reason random graphs are hard instances is that they contain many edges but no large bipartite graphs. Intuitively, this makes it hard for $\times$-gates to save a lot of space (we make this more formal below).
The absence of large bipartite graphs implies that certain subcircuits encode a small number of homomorphisms, and hence the overall circuit must be big.

Fundamentally different is how we find such subcircuits: we associate parts of the circuit with positions of the \emph{cops-and-robbers game}, and prove lower bounds via its connection to tree-width.

\subsection{Cops-and-Robbers}
\label{sec:CnR}

The well-known \emph{cops-and-robber game}~\cite{DBLP:journals/jct/SeymourT93}
is a two-player game, 
introduced in the 1990s by Seymour and Thomas, and
is played between the \emph{cop player} and the \emph{robber player} on a graph $\graphG$.
We often also simply refer to them as the \emph{cops} and the \emph{robber}.
The robber player controls a robber who moves along edges of the graph. The cops player controls a set of cops $C$ who try and catch the robber by `landing' on top of him.
The aim of the robber is to avoid capture.

In more detail, a round of the game begins by the cops players announcing some subset $C' \subseteq C$ of the cops they will move and the new location of these cops. The cops $C'$ are then removed from the graph and the robber can then move to a new vertex in the graph, along a path which does not contain any of the remaining cops. Afterwards, the cops $C'$ are placed on their new location.  
This is often described as the cops flying in helicopters to their new target location, during which time the robber can move.
At the end of the round, if we delete all cop occupied vertices, the graph is split into one or more connected components, one of which contains the robber. Observe, that the actual vertex within this connected component occupied by the robber has no impact on the game. Hence we denote the position of the robber as the connected component he is positioned in and call it the \emph{escape space (of the robber)}.

Formally, a position in the game is a pair $(X,Y)$, where $X\subseteq V(\graphG)$  is the position of the cops and $Y \subseteq V(\graphG)$ is the escape space of the robber 
(intuitively the exact position of the robber does not matter, only the connected component he is in).
A \emph{play} is a series
\[
	(X_1,Y_1),(X_2,Y_2),\dots
\]
of positions, where in round $i \geq 1$, the cops select $X_i \subseteq V(\graphG)$ and the robber selects a connected component $\graphG[Y_i]$ from $\graphG[V(\graphG) \setminus X_i]$ such that there is a path from $Y_{i-1}$ to $Y_i$ in $\graphG[V(\graphG) \setminus (X_{i-1} \cap X_i)]$.
In case $i = 1$, $X_0 = \emptyset$ and $Y_0 = V(\graphG)$.
After a finite number of rounds, the cops declare the play to be \textit{over}.
If at some point $Y_i = \emptyset$ the cops win the play, otherwise the robber wins.

This is a slight deviation from the standard definition of cops and robbers, where a play is over, when the cops catch the robber while the robber wins infinite plays.
We now shortly motivate the use of this definition.
Recall that we want to associate with every sink-to-input wire-path of the circuit a cop-winning play.
It is possible, that the cops catch the robber, before they reach the last position associated with the wire-path.
Hence, we introduce the non-standard notion of cops declaring a play to be over in their last position, even if they already caught the robber before.

A \emph{strategy} for the cop player on a graph $\graphG$ is a function, that associates with every partial play $(X_1,Y_1), \dots ,(X_i,Y_i)$ a new cop position $X_{i+1} \subseteq V(\graphG)$ or decides the play is over.
A strategy is a \emph{winning strategy}, if every possible play played according to the strategy is winning for the cops.
For $k \in \N$, a winning strategy is a \emph{ $k$-winning strategy}, if in any position occurring in it, the cop player deploys at most $k$ cops, meaning $|X| \leq k$ in every position $(X,Y)$ of the play.

\begin{remark}
	An often useful property is \emph{monotonicity}. A play is \emph{monotone} the escape space of the robber never increases and a strategy is \emph{monotone}, if every possible play played according to the strategy is monotone.
	
	In fact, all strategies we construct in this paper are monotone.
	An important result by Seymour and Thomas~\cite{DBLP:journals/jct/SeymourT93} is that monotone cops and robbers is equivalent to its non-monotone version.
	And this result translates to all variants we introduce in this paper.
	Hence, in the following we make no mention of monotonicity.
\end{remark}

For technical reasons, we also introduce the \emph{explicit-escape-space cops-and-robber game}, which is a non-standard variant of the cops-and-robber game. Here, the robber is invisible to the cops. This means the cops do not know which connected component the robber is in. However after each turn, the cops must choose a partition of the escape space, such that any connected component is fully contained in an element of the partition.
The escape space of the robber is hence a union of connected components. Note that the cops can always choose the discrete partition and hence discover the position of the robber. Therefore, the variant is equivalent to the
standard cops-and-robber game.

While the classical cops-and-robber game captures tree-width, there are also the \emph{invisible-robber} and the \emph{ultra-monotone} variant, which capture path-width and tree-depth, respectively. 
These are used for the lower bounds on other circuit classes, and we now introduce them.

In the \emph{invisible-robber cops-and-robber game}, the position of the robber is not transmitted to the cops at any point; he is invisible to them.
For example, if a cop is placed on a node splitting $\graphG$ into two disconnected connected components, the cops do not know which one the robber moved into. Therefore, the cops must have a single strategy which ensures they catch the robber in both cases in order to win. This is different to the non-invisible game, where the cops could play in different ways depending on where the robber moves. 
Hence, in the invisible game we define the escape space of the robber to be the union of the possible connected components he could be positioned in. Formally, this is a one-player game: there are no decisions for the robber to make.
Bienstock and Seymour~\cite{DBLP:journals/jal/BienstockS91} showed, that the cops have a (monotone) $k$-winning strategy for the invisible-robber cops-and-robber game if, and only if $k \geq \pw(\graphG) + 1$.

The \emph{ultra-monotone cops-and-robber game} is a variant of the cops-and robber game, where the cops, once placed, can no longer be moved.
Ganian et al.~\cite{DBLP:journals/dam/GanianHKLOR14} first showed that the cops have a (monotone) $k$-winning strategy for the ultra-monotone cops-and-robber game if, and only if $k \geq \td(\graphG)$.

\subsection{Right-Hand Side Instances and Small Vertices}
\label{ss:bad-instances}
Our aim is to connect a cops-and-robbers game played on a graph $\graphG$ to the size of {\ctc} needed to represent $\Hom(\graphG, \graphH)$ for certain graphs $\graphH$.
The key property is that $\graphH$ contains no $\graphK_{x,x}$ subgraph for $x \ge 3\log n $, where $n = |V(\graphH)|$; we call such a graph \textit{big-biclique free}. Furthermore $\graphH$ must permit a large number of homomorphisms.
Random graphs satisfy this, as per the following lemma by Berkholz and Vinall-Smeeth proved via a standard application of the probabilistic method.

\begin{lemma}[{\cite[Lemma 8]{DBLP:conf/icalp/BerkholzV23}}] \label[lemma]{lem:random_graph}
	For every $k \in \mathbb{N}$ there exists some $c_k \in \mathbb{R}^{+}$ such that for every sufficiently large integer $n$ there is a
	graph $\graphH = \graphH(n,k)$ with $n$ vertices, such that
	\begin{enumerate}
		\item $\graphH$ is big-biclique free, and
		\item $|\Hom(G, \graphH)| \geq c_{k} \cdot n^{k}$ for any graph $\graphG$ with $k$ vertices.
	\end{enumerate}
\end{lemma}

The idea is that if $\graphG$ has $k$-vertices we use $\graphH(n,k)$ as our bad instance (for sufficiently large $n$).

If a graph is big-biclique free, it implies that certain variables in the graph have a small image, which is made formal by the following definition -- also deployed in \cite{DBLP:conf/icalp/BerkholzV23,DBLP:conf/icdt/BerkholzV26}.
We call a variable $v \in V(\graphG)$ \emph{small in $S \subseteq \Hom(\graphG,\graphH)$}, if 
\[
|\img_{S}(v)| = |\{a \mid h(v)=a, h\in S\}| \le 3\log n.
\]
If a variable $a$ is small in $S(C \mid c)$, where $c$ is a gate or wire, we also say that \textit{$a$ is small at $c$}.
If a set $S$ has $t$ small vertices then we have the easy upper bound $|S| \le (3\log n)^t \cdot n^{k-t}$.
The following standard lemma gives the key property of small vertices.

\begin{lemma}
	\label[lemma]{cor:circuit-smallvert}
	Let $\graphG, \graphH$ be graphs, where $\graphH$ is big-biclique free, and $g$ be a gate of a {\ctc} computing $\Hom(\graphG, \graphH)$. For every $\{a,b\} \in E(\graphG)$ such that $a \in \vardown(g)$ and $b \in \varup(g)$, at least one of $a$ or $b$ must be small in $S(C \mid g)$.
\end{lemma}
The lemma is implicitly used in prior work~\cite{DBLP:conf/icalp/BerkholzV23,DBLP:conf/icdt/BerkholzV26}. We give a full proof for completeness. It is a consequence of the standard framework for proving lower bounds on {\ctc}s, introduced by Bova, Capelli, Mengel, and Slivovsky~\cite{DBLP:conf/ijcai/BovaCMS16}. We first explain this approach and show how it yields Lemma~\ref{cor:circuit-smallvert}.

The central idea in prior work for proving lower bounds on the size of {\ctc}s is via a connection to combinatorial rectangles from communication complexity.
For $X,D$ finite sets, $(Y,Z)$ a partition of $X$ and $Q$ a set of functions from $X \to D$,
we call $Q$ a \textit{$(Y,Z)$-rectangle} if $Q = Q\restrict_{Y} \times Q\restrict_{Z}$.

The link between rectangles and circuits is established via proof trees.
A \textit{proof tree of a {\ctc} $C$} is a subcircuit of $C$ that can be constructed iteratively as follows: we begin by adding the sink $s$ to the proof tree. 
For a gate $g$ already in the proof tree we make the following case distinction. If $g$ is a $\times$-gate, we add all children of $g$ and the wires to them to the proof tree. If $g$ is a $\cup$-gate, we add exactly one child of $g$ and the wire to it to the proof tree. It is easy to see, that a proof tree represents a single function from the variables $X$ to the domain $D$ of $C$; that is $|S(T)| = 1$ for all proof trees $T$ of $C$.
We denote the set of all proof trees of $C$ by $\PT(C)$.
The set of all functions passing through a gate or wire $c$ is denoted by $S(C \mid c)$ and is formally defined to be the set of all functions computed by proof trees containing $c$.

The crucial observation is, that for every gate $g$, $S(C \mid g)$ is a rectangle.
\begin{lemma}[{\cite[Theorem~1]{DBLP:conf/ijcai/BovaCMS16}}]
	\label[lemma]{lem:circuit-rectangle-full-version}
	Let $C$ be a {\ctc} and $g$ be a gate of $C$.
	Then $S(C \mid g)$ is a $(\vardown(g),\varup(g))$-rectangle
\end{lemma}
The standard idea for proving lower bounds on {\ctc}s is to find a set of wires or gates $W$, such that for every proof tree $T \in \PT(C)$ there is a $w \in W$ such that $w \in T$.
Then $\bigcup_{w \in W} S(C \mid w) = S(C)$ and we call $\{ S(C \mid w) \mid w \in W\}$ a \textit{rectangle cover of $S(C)$}.
Then if we find such a rectangle cover that is big, the circuit must be big as well, because $|C| \geq |W|$.

While in previous work, such wires have been chosen so that there underlying partition is \emph{balanced},
we obtain better bounds by wires according to the cops-and-robbers game. We now connect rectangles to small-vertices.

\begin{lemma}
	\label[lemma]{lem:rectangle-smallvert-full-version}
	Let $\graphG, \graphH$ be graphs, where $\graphH$ is big-biclique free. Further, let $(Y,Z)$ be a partition of $V(\graphG)$, $Q \subseteq \Hom(\graphG, \graphH)$ be a $(Y,Z)$-rectangle, and let $\{a,b\} \in E(\graphG)$ such that $a \in Y$ and $b \in Z$.
	Then either $a$ or $b$ must be small in $Q$.
\end{lemma}
\begin{proof}
	Let $u \in \img_{Q}(a)$ and $v \in \img_{Q}(b)$. Then there exists $h_u, h_v \in Q$ such that $h_u(a) = u$ and $h_v(b) = v$. Since $Q$ is a $(Y,Z)$-rectangle we also have that 
	\[
	h := h_u \restrict_{Y} \times\; h_v \restrict_{Z}\; \in R \subseteq \Hom(\graphG, \graphH).
	\]
	Since $\set{a,b} \in E(\graphG)$ and $h$ is a homomorphism from $\graphG$ to $\graphH$ it follows that $\set{h(a), h(b)} = \set{u,v} \in E(\graphH)$. 
	Therefore, there is an edge between every variable of $\img_{Q}(a)$ and every variable of $\img_{Q}(b)$ in $\graphH$.
	On the other hand, $\graphH$ contains no $\graphK_{x,x}$ subgraph for $x \ge 3\log n$. 
	Therefore, $\img_{Q}(a)$ or $\img_{Q}(b)$ has size at most $3\log n$, i.e. at least one of $a$ or $b$ is small in $R$.
\end{proof}
Overall, we have established the link between $S(C \mid g)$ and small vertices.
\begin{proof}[Proof of Lemma~\ref{cor:circuit-smallvert}]
	By \cref{lem:circuit-rectangle-full-version} we have that $S(C \mid g)$ is a rectangle over the partition $(\vardown(g), \varup(g))$, the result follows by Lemma~\ref{lem:rectangle-smallvert-full-version}.
\end{proof}

\subsection{From Cops and Robbers to Circuit Lower Bounds}
\label{ss:graph-bounds}

 For a wire $w = (g_1,g_2)$, we call $g_1$ the \emph{tail} and $g_2$ the \emph{head} of $w$ and let $\var(w) := \var(g_1)$.
A \textit{sink-rooted wire-path} is a sequence of wires $w_1,...,w_k$ such that the head of $w_1$ is the sink and for $i \in [k-1]$ the head of $w_{i+1}$ is the tail of $w_i$.
When the tail of $w_k$ is an input gate, we call it a \textit{sink-to-input wire-path}. The crucial idea is to associate with each wire $w$ of $C$ a position for the cops in a cops-and-robbers game, where the cops are placed on the set of variables which are `small at that wire', i.e. on the set 
\[ 
X(w):= \setcond{v \in V(\graphG)}{|\img_{S(C \mid w)}(v)| \leq 3 \log n}.
\]
For technical reasons, we also define $X(g)$ analogously where $g$ is a gate. 

To prove a lower bound on $|C|$ we use the following high level strategy. First we show that the positions occurring along any proof tree of $C$ encode a cop winning strategy in the cops and robbers game on $\graphG$. Recall, that if $\graphG$ has high tree-width, then many cops are required in any cop winning strategy. Therefore, there is some wire $w$ in every proof tree where $X(w)$ is large, i.e. where there are many small variables. This upper bounds the size of $S(C \mid w)$. It is then easy to obtain a lower bound on $|C|$, via standard arguments drawing from the work of Bova, Capelli, Mengel, and Slivovsky~\cite{DBLP:conf/ijcai/BovaCMS16}.
We now formalise this sketch.

To be more precise, the circuit encodes a winning strategy in the explicit-escape-space cops-and-robber game, see \cref{sec:CnR}.
Together with their position, the cops also choose a partition on the resulting escape space such that all connected components are fully contained in an element of the partition. For this partition and the escape space of the robber, the following definitions are needed.

We define $Y(X,w') := \vardown(w') \setminus X$, that is all variables occurring below a wire $w'$ which are not in $X$. Similarly, we define $Y(X, g):= \vardown(g) \setminus X$ for a gate $g$.
Then we define a partition $\mathcal{P}(X,g)$ of $Y(X,g)$ as follows:
\[
\mathcal{P}(X,g):=
\begin{cases}
	\{Y(X,g)\},& \text{if $g$ is a $\cup$-gate or an input gate
	}\\
	\{Y(X,w'_1),\dots,Y(X,w'_k)\},
	&\text{if $g$ is a $\times$-gate with incoming wires $w'_1, \dots, w'_k$.} 
\end{cases}
\]
Observe that if $g$ is a $\times$-gate with incoming wires $w'_1, \dots, w'_k$ we have that $\vardown(w'_i) \cap \vardown(w'_j) = \emptyset$ for all $i \neq j$, by the definition of a {\ctc}. Therefore, $Y(X,w'_i) \cap Y(X,W'_j)$ are disjoint for all $i \neq j$. Since also $\bigcup_{i \in [k]} \vardown(w'_i) = \vardown(g)$ it follows that $\mathcal{P}(X,g)$ really is a partition of $Y(X,g)$.

Now we can describe the position corresponding to wire $w = (g,p)$ in $C$. As mentioned the cops lie on $X(w)$. Before the cops choose a partition, the robber escape space is $Y(X(w), g)$: the variables in $C_g$ except the small variables occupied by the cops. The cops then choose the partition $\mathcal{P}(X(w),g)$ of $Y(X(w),g)$ and the robber declares which part of it they are in. This leads to a final escape space of the form $Y(X(w),w')$ for some wire $w'$ whose head is $g$. This follows even in the case where $g$ is a $\cup$-gate as then $Y(X(w),g) = Y(X(w), w')$ for any incoming wire $w'$ to $g$.

Towards showing that the circuit encodes winning strategies for the cops, we first show that the position corresponding to a wire is well-defined and -- more strongly -- that any sink-to-input wire-path in $C$ encodes a winning play for the cops.

\begin{lemma}
	\label[lemma]{lem:path-is-partial-play-ctc}
	Let $\graphG, \graphH$ be graphs, where $\graphH$ is big-biclique free, $C$ be a {\ctc} computing $\Hom(\graphG, \graphH)$, and $w_1,\dots, w_{j}$ be 
	a sink-rooted wire-path. Then
	\[
	\mathsf{CR}(w_1, \dots, w_j) := (X(s),Y(X(s),w_1)),(X(w_1), Y(X(w_1), w_2)), \dots, (X(w_{j-1}), Y(X(w_{j-1}), w_j))
	\]
	is a monotone partial play of the explicit-escape-space cops-and-robber game on $\graphG$, where in position $X(w)$ the cops use partition $\mathcal{P}(X(w),g)$, where $g$ is the tail of $w$.
	Moreover, if the tail of $w_j$ is an input gate $\mathsf{CR}(w_1, \dots, w_j), (X(w_j), \emptyset)$ with the same rules is a cop-winning play.
\end{lemma}
\begin{proof}	
	For the base case, note that $X(s)$ is obviously a monotone move for the cops. The robber can move anywhere in $V(\graphG) \setminus X(s) = Y(X(s), s)$, and then the round ends by the cop player choosing the partition $\mathcal{P}(X(s),s)$. If $s$ is a $\cup$-gate this is the trivial partition so is clearly a valid cops move. So suppose instead that $s$ is a $\times$-gate with incoming wires $w'_1, \dots, w'_k$. Then we need to argue that  $\graphG[Y(X(s), w'_i)]$ is a union of connected components of $\graphG[Y(X(s), s)]$, for every $i \in [k]$. Assuming this is the case, the robber can always choose $Y(X(s), w_1) = \vardown(w_1) \setminus X(s)$ to be his escape space, which concludes the base case.
	
	So for the base case, it remains to show that each $\graphG[Y(X(s), w'_i)] = \var(w'_i)\setminus X(s)$ is a union of connected components.
	So suppose, seeking a contradiction, that this is not the case for some $i \in [k]$. Then there is an edge $(u,v) \in E(\graphG)$ such that $u \in Y(X(s), w'_i)$ and $v \in Y(X(s), w'_j)$ for some $j \in [k] \setminus \set{i}$. Therefore, $u,v \notin X(s)$, i.e. neither $u$ or $v$ is small at $s$. 
	But on the other hand, since $i \neq j$ we have that $u \in \vardown(w'_i) := \vardown(g')$ and $v\in \varup(w'_i) := \varup(g')$, where $g'$ is the tail of $w'_i$.
	Therefore,
	by \cref{cor:circuit-smallvert}, at least one of $u$ and $v$ is small in $S(C \mid g')$. And since $s$ is a $\times$-gate and the sink, we have that $S(C \mid s) = S(C \mid g')$. Therefore, either $u$ or $v$ is small at $s$, a contradiction.
	
	For the inductive step, let $j \geq 1$ and $w_1,\dots,w_{j+1}$ be a chain of gates starting from the sink. By the induction hypothesis we know that $\mathsf{CR}(w_1, \dots, w_j)$
	is a partial monotone play of the explicit-escape-space cops-and-robber game on $\graphG$ and we need to show that $\mathsf{CR}(w_1, \dots, w_{j+1})$ is as well.
	
	Moving the cops from $X(w_{j-1})$ to $X(w_{j})$ is a valid cops move.
	Recall, that in the game the cops on $X(w_{j-1}) \setminus X(w_{j})$ are removed, then the robber can move; we call this position the \emph{intermediate position}. After the robber moves
	the rest of the cops are `helicoptered in' so that $X(w_{j})$ is covered. The next claim shows that in the intermediate position the escape space of the robber does not grow. In particular, this shows that the cops strategy is monotone.
	
	\begin{proof_claim} \label{claim:int-pos-monotone-treewidth-full-version}
		In the intermediate position, $V(\graphG) \setminus Y(X(w_{j-1}),w_j)$ remains inaccessible to the robber.
	\end{proof_claim}
	\begin{subproof}
		In the intermediate position the remaining cops lie on $X(w_{j-1}) \cap X(w_{j})$ and the robber starts in $Y(X(w_{j-1}),w_j) = \vardown(w_{j}) \setminus X(w_{j-1})$. We need to show that the robber cannot move anyway outside of $Y(X(w_{j-1}),w_j)$, i.e. to anywhere in
		\[
		V(\graphG) \setminus Y(X(w_{j-1}), w_j) 
		= \varup(w_j) \cup X(w_{j-1})
		= \varup(w_{j}) \cup (X(w_{j-1}) \cap \vardown(w_{j-1})). 
		\]
		
		We first show that $X(w_{j-1}) \cap \vardown(w_{j-1}) \subseteq X(w_{j-1}) \cap X(w_{j})$, i.e. that this set is still occupied by the cops in the intermediate position. Towards this,  the key observation is that 
		\[
		S(C \mid w_j) \restrict_{\vardown(w_{j-1})} \subseteq S(C \mid w_{j-1}) \restrict_{\vardown(w_{j-1})}.
		\]
		From this it follows that 
		$X(w_{j-1}) \cap \vardown(w_{j-1}) \subseteq X(w_{j}) \cap \vardown(w_{j-1})$. In particular, $X(w_{j-1})\cap\vardown(w_{j-1})= (X(w_{j-1})\cap X(w_j))\cap \vardown(w_{j-1})$. So $X(w_{j-1}) \cap \vardown(w_{j-1}) \subseteq X(w_{j-1}) \cap X(w_{j})$, as claimed.
		
		It remains to show that $\varup(w_{j}) \setminus (X(w_{j-1}) \cap X(w_j))$ remains inaccessible to the robber in the intermediate position. Note that $\varup(w_{j}) = \varup(g)$, where $g$ is the tail of $w_j$.
		Let $\set{a,b} \in E(\graphG)$, with $a \in \varup(g) \setminus  (X(w_{j-1}) \cap X(w_j))$ and $b \in \vardown(g) \setminus (X(w_{j-1}) \cap X(w_j))$. By \cref{cor:circuit-smallvert}, either $a$ or $b$ is small in $S(C \mid g)$. 
		The same variable is therefore also small in $S(C \mid w_{j-1})$. Thus one of $a$ or $b$ is contained in $X(w_{j-1}) \cap X(w_j)$, a contradiction. Therefore, there is no such edge $\{a,b\}$. 
		It follows that $\varup(w_{j}) \setminus (X(w_{j-1}) \cap X(w_j))$ remains inaccessible to the robber, as required.
	\end{subproof}

	We next analyse the escape space of the robber when the cops land their helicopters. By claim~\ref{claim:int-pos-monotone-treewidth-full-version} in the intermediate position the escape space of the robber is $Y(X(w_{j-1}), w_j) = \vardown(w_j) \setminus X(w_{j-1})$. Therefore, once the cops land on $X(w_{j})$ we have that the escape space is $\vardown(w_{j}) \setminus X(w_{j}) = Y(X(w_{j}),g)$, where $g$ is the tail of $w_j$.
	
	Recall, that the cops choose the partition  $\mathcal{P}(X(w_j),g)$ of the escape space.
	We have to show that any connected component is fully contained in an element of the partition.
	If $g$ is a $\cup$-gate, $\mathcal{P}(X(w_j),g)$ is the trivial partition so this clearly holds.
	So suppose instead that $g$ is a $\times$-gate with incoming wires $w'_1,...,w'_k$. We need to argue that $\graphG[Y(X(w_j),w'_i)]$ is a union of connected components of $\graphG[Y(X(w_j),g)]$ for every $i \in [k]$.
	Assuming this is the case, the robber can always choose $Y(X(w_j),w_{j+1}) = \var(w_{j+1}) \setminus X(w_j)$ to be his escape space, concluding the induction step.
	
	So it remains to show that each $\graphG[Y(X(w_j), w'_i)] = \var(w'_i)\setminus X(w_j)$ is a union of connected components.
	Suppose, seeking a contradiction, that this is not the case for some $i \in [k]$. Then there is an edge $(u,v) \in E(\graphG)$ such that $u \in Y(X(w_j), w'_i)$ and $v \in Y(X(w_j), w'_j)$ for some $j \in [k] \setminus \set{i}$. Therefore, $u,v \notin X(w_j)$, i.e. neither $u$ or $v$ is small at $w_j$.
	But on the other hand, since $i \neq j$ we have that $u \in \vardown(w'_i) := \vardown(g')$ and $v\in \varup(w'_i) := \varup(g')$, where $g'$ is the tail of $w'_i$. Therefore,
	by \cref{cor:circuit-smallvert}, at least one of $u$ and $v$ is small in $S(C \mid g')$. And since $g$ is a $\times$-gate we have that $S(C \mid g) \subseteq S(C \mid g')$. Therefore, either $u$ or $v$ is small at $g$ and thereby at $w_j$, a contradiction.

	Finally, suppose the tail of $w_j$ is an input gate $g_{\text{in}}$ labelled with $v \mapsto d$.
	Then $\vardown(w_j) = \{v\}$ and $Y(X(w_{j-1}), w_j) = \vardown(w_j) \setminus X(w_{j-1}) \subseteq \{v\}$. $X(w_j)$ certainly contains $v$ and is by the argumentation above a monotone move with $Y(X(w_j), g_{\text{in}}) = \emptyset$, and thereby $\mathcal{P}(X(w_j), g_{\text{in}}) = \emptyset$. Hence the resulting escape space of the robber is empty. 
	Therefore, as their next move the cops may declare the play to be over, making it a winning play for the cops.
	This concludes the proof of the lemma.
\end{proof}

A sink-to-input wire-path of the circuit describes a winning play for the cops, where the choices of the robber depend on which input to each $\times$-gate is on the path.
In a proof tree, there is a path for every possible input at a $\times$-gate, and therefore each proof tree encodes a winning strategy for the cops.
\begin{corollary}
	\label[corollary]{cor:proof-tree-is-strategy-ctc}
	Let $\graphG,\graphH$ be graphs, such that $\graphH$ is big-biclique free. Further let $C$ be a {\ctc} computing $\Hom(\graphG,\graphH)$, $T \in \PT(C)$ be a proof tree of $C$, and $w_1, \dots, w_j$ be a sink-rooted wire-path of $T$.
	Then the following is a winning-strategy for the cops in the explicit-escape-space cops-and-robber game:
	\begin{itemize}
		\item For every partial play $\mathsf{CR}(w_1, \dots, w_j)$ the cops choose $X(w_j)$ as their next position.
		\item The cops choose partition $\mathcal{P}(X(w_j),g)$ of the resulting escape space, where $g$ is the tail of $w_j$.
		\item Afterwards, if the tail of $w_j$ is an input node, the cops to declare the play to be over.
	\end{itemize}
	Slightly abusing notation, we define $w_j:=s$ for the empty wire-path, where $s$ is the unique sink of $C$.
\end{corollary}
\begin{proof}
	We first prove by induction on $j$ that every partial play played according to the described strategy is of form $\mathsf{CR}(w_1, \dots, w_j)$ for a sink-rooted wire-path $w_1, \dots, w_j$ fully contained in $T$.
	
	For the base case, $j = 0$, the sink-rooted wire-path $w_1,...,w_j$ is by convention the empty path $\epsilon$. The cops start with position $X(s)$ and choose the partition $\mathcal{P}(X(s),s)$.
	If $s$ is a $\cup$-gate, then $\mathcal{P}(X(s),s) = (Y(X(s),s))$.
	Then $Y(X(s),s) = Y(X(s),w')$ for any incoming wire $w'$ of $s$. So let $w_1$ be the incoming wire to $s$ occurring in $T$.
	Then the resulting partial play is $\mathsf{CR}(w_1)$ and $w_1 \in T$. 
	If $s$ is a $\times$-gate with incoming wires $w'_1,...,w'_k$, then $\mathcal{P}(X(s),s) = (Y(X(s),w'_1),...,Y(X(s),w'_k))$. Then the robber chooses some $Y(X(s),w'_i)$ and the resulting partial play is $\mathsf{CR}(w'_i)$. So setting $w_1 = w'_i$ completes the base case. 
	
	For $j > 0$, $w_1,...,w_j$ is a sink-rooted wire-path contained in $T$. Then the cops play $X(w_j)$ in position $\mathsf{CR}(w_1, \dots, w_j)$ and choose a partition $\mathcal{P}(X(w_j),g)$, where $g$ is the tail of $w_j$.
	If $g$ is a $\cup$-gate, then $\mathcal{P}(X(w_j),s) = (Y(X(w_j),g))$.
	Then $Y(X(w_j),g) = Y(X(w_j),w')$ for any incoming wire $w'$ of $g$. So let $w_{j+1}$ be the incoming wire of $g$ occurring in $T$. Then the resulting position is $\mathsf{CR}(w_1,...,w_{j+1})$ and $w_{j+1} \in T$. Therefore, $w_1,...,w_{j+1}$ is a sink-rooted wire-path contained in $T$.
	If $g$ is a $\times$-gate with incoming wires $w'_1,...,w'_k$, then $\mathcal{P}(X(w_j),g) = (Y(X(w_j),w'_1),...,Y(X(s),w'_k))$. Then the robber chooses some $Y(X(s),w'_i)$ and the resulting partial play is $\mathsf{CR}(w_1, \dots ,w_k, w'_i)$. Since every incoming wire to $g$ is contained in $T$, this position is again of the required form.
	
	It remains to show, that every play played according to the strategy is winning.
	The circuit is finite, hence we always reach a position $\mathsf{CR}(w_1, \dots, w_j)$, where $w_j$ is an input gate.
	The next position of the cops is $X(w_j)$. Then by \cref{lem:path-is-partial-play-ctc}, $\mathcal{P}(X(w_j)) = \emptyset$ and $(X(w_j), \emptyset)$ is the resulting position.
	In their next move, the cops declare the play to be over, and $\mathsf{CR}(w_1, \dots, w_j),(X(w_j), \emptyset)$ is a winning play for the cops.
\end{proof}

If $\graphG$ has large tree-width, there exists a position, where at least $\tw(\graphG) + 1$ cops are deployed. Hence, every proof tree contains a wire, where at least $\tw(\graphG) + 1$ vertices are small, giving us the following upper bound on the number of homomorphisms.
\begin{corollary}
	\label[corollary]{cor:proof-tree-wire-bound}
	Let $\graphG, \graphH$ be a graph, where $\graphH$ on $n$ vertices is big-biclique free. Further, let $C$ be a {\ctc} computing $\Hom(\graphG,\graphH)$, and $T \in \PT(C)$ be a proof tree of $C$.
	Then there exists a wire $w_T \in T$ such that $|S(C \mid w_T)| \leq n^{|V(\graphG)| - \tw(\graphG) - 1} \cdot (3 \log n)^{\tw(\graphG) + 1}$.
\end{corollary}
\begin{proof}
	Recall that in every winning strategy for the cops in the explicit-escape-space cops-and-robber game on $\graphG$ there is a position, where at least $\tw(\graphG) + 1$ cops are deployed.
	Therefore, by \cref{cor:proof-tree-is-strategy-ctc}, for every proof tree $T \in \PT(C)$,
	there is a wire $w_T$ such that $X(w_T)$ contains at least $\tw(\graphG) + 1$ variables.
	We know by definition, that every variable in $X(w_T)$ is small in $S(C \mid w_T)$, yielding
	\[
	|S(C \mid w_T)|
	\leq n^{|V(\graphG)| - |X(w_T)|} \cdot (3 \log n)^{|X(w_T)|} 
	\leq n^{|V(\graphG)| - \tw(\graphG) - 1} \cdot (3 \log n)^{\tw(\graphG) + 1}. \qedhere
	\]
\end{proof}

We can now prove Theorem~\ref{thm:lb-treewidth-graph} via standard techniques, similar to Bova et al.~\cite{DBLP:conf/ijcai/BovaCMS16}.

\begin{proof}[Proof of Theorem~\ref{thm:lb-treewidth-graph}]
	Let $n$ be sufficiently big, let $\graphH = \graphH(n,|V(\graphG|))$ be the graph provided by \cref{lem:random_graph}, and let $C$ be a {\ctc} computing $\Hom(\graphG, \graphH)$.
	By \cref{cor:proof-tree-wire-bound}, we can associate with every proof tree $T \in \PT(C)$ a wire $w_T \in T$ such that 
	\[
	|S(C \mid w_T)| \leq n^{|V(\graphG)| - \tw(\graphG) - 1} \cdot (3 \log n)^{\tw(\graphG) + 1} =: U.
	\]
	For $W(C) := \{w_T \mid T \in \PT(C)\}$ it holds $\bigcup_{w \in W(C)} S(C \mid w) = \bigcup_{T \in \PT(C)} S(C \mid w_T) = S(C)$. Hence,
	\begin{equation*}
		|S(C)| 
		\;\leq\; \sum_{w \in W(C)} |S(C \mid w)|
		\;\leq\; \sum_{w \in W(C)} U
		\;\leq\; |W(C)| \cdot U
		\;\leq\; |C| \cdot U
	\end{equation*}
	and since $|S(C)|= |\Hom(\graphG,\graphH)| \geq c_k \cdot n^k$ by \cref{lem:random_graph}, it holds for $k:=|V(\graphG)|$
	\begin{equation*}
		|C| \geq \frac{|S(C)|} {U} 
			\geq \frac{c_{k} n^{k}}{n^{k - \tw(\graphG) - 1} \cdot (3 \log n)^{\tw(\graphG) + 1}} 
		= \frac{c_{k} n^{\tw(\graphG) + 1}}{(3 \log n)^{\tw(\graphG) + 1}}
		= \Omega\left(\frac{m^{(\tw(\graphG) + 1)/2}}{\log^{\tw(\graphG) + 1}(m)}\right). 
		\qedhere
	\end{equation*}
\end{proof}

\subsection{\texorpdfstring{Modifying the Argument for {\Cdecc s} and {\Ctf s}}{Modifying the Argument for Cup-Decision Circuits and Union-Product Formulas}}
\label{ss:mod-argument}

It is now easy to modify the proof for {\cdecc s} and {\ctf s}.
 It is well-known that path-width and tree-depth are characterised by the invisible-robber and ultra monotone cops-and-robber games respectively. These can each be seen as restrictions on the power of the cops in the explicit escape-space cops and robbers game. In the invisible-robber variant the restriction is that the cops must always choose the trivial partition of the escape space. And in the ultra-monotone variant the restriction is that the cops cannot move already-placed cops. On the other hand, {\cdecc}s and {\ctf}s are both restrictions of {\ctc}s. Thus we just need to observe that these two types of restrictions `match-up'.

\begin{corollary} \label[corollary]{cor:lower-bound-cdecc-graph}
	For any graph $\graphG$ there exist arbitrary large graphs $\graphH$ with $m$ edges such that any {\cdecc} of $\Hom(\graphG,\graphH)$ has size
	$\Omega(m^{(\pw(\graphG) + 1)/2} / \log^{\pw(\graphG) + 1}(m)).$
\end{corollary}
\begin{proof}
	Let $\graphH$ be as in the proof of Theorem~\ref{thm:lb-treewidth-graph} and $C$ be a {\cdecc} computing $\Hom(\graphG,\graphH)$.  Then $C$ is in particular a {\ctc}, so for every proof tree $T$ of $C$ there is a corresponding winning strategy for the cops in the explicit-escape-space cops-and-robbers game; namely that given in Corollary~\ref{cor:proof-tree-is-strategy-ctc}. The key claim is that the cops always choose the trivial partition in this strategy. Assuming this claim, it follows that this is actually a winning strategy of the invisible-robber cops-and-robber game on $\graphG$. Therefore, at some point in this winning strategy at least $\pw(\graphG)+1$ cops must be placed and the result follows by the same proof as Theorem~\ref{thm:lb-treewidth-graph}, by replacing every reference to tree-width with path-width.
	
	It remains to show the claim. So let $T$ be a proof tree of $C$ and let $w$ be a wire of $T$ with tail $g$. We need to show that $\mathcal{P}(X(w_j), g)$ is the trivial partition. 
	If $g$ is a $\cup$-gate, this follows directly from the definition of $\mathcal{P}(X(w_j), g)$. So suppose that $g$ is a $\times$-gate.
	Since $C$ is a {\cdecc} every $\times$ gate occurs within a decision gadget. Therefore, the subcircuit rooted at $g$ is of the form
	form $\{x \mapsto d\} \times C(d)$ for a variable $x \in \var(g)$ and some $d$ in the domain, where $C(d)$ is a {\cdecc}.
	Therefore, $\mathcal{P}(X(w),g)$ partitions $Y(X(w),g)$ into $Y(X, w_1')$ and $Y(X, w_2')$ where $w_1'$ is the wire with tail $\{x \mapsto d\}$ and $w_2'$ is the unique other in-wire of $g$. 
	Moreover, clearly $x \in X(w)$; its image has size one. Therefore, 
	\[ 
	Y(X(w), w_1') = \var(w_1') \setminus X(w) = \set{x} \setminus \set{x} = \emptyset.
	\]
	It follows that $\mathcal{P}(X(w),g)$ is the trivial partition, which concludes the proof. 
\end{proof}
A similar proof connects {\ctf s} and tree-depth.

\begin{corollary} \label[corollary]{cor:lower-bound-ctf-graph}
	For any graph $\graphG$ there exist arbitrary large graphs $\graphH$ with $m$ edges such that any {\ctf} of $\Hom(\graphG,\graphH)$ has size
	$\Omega(m^{\td(\graphG)/2} / \log^{\td(\graphG)}(m)).$
\end{corollary}
\begin{proof}
	Let $\graphH$ be as in the proof of Theorem~\ref{thm:lb-treewidth-graph} and
	$C$ be a {\ctf} computing $\Hom(\graphG,\graphH)$. Then $C$ is in particular a {\ctc}, so for every proof tree $T$ of $C$ there is a corresponding winning strategy for the cops in the explicit-escape-space cops-and-robbers game; namely that given in Corollary~\ref{cor:proof-tree-is-strategy-ctc}. 
	This time the key claim is that going down the circuit any small variable stay smalls. 
	This is the case, since for wire $w$ there is only one wire $p$ such that the tail of $p$ is the head of $w$, and therefore any homomorphism going through $w$ also goes through $p$. Thus $S(C \mid w) \subseteq S(C \mid p)$
	Hence $X(p) \subseteq X(w)$, i.e. in the game a cop is never removed once it is placed, which exactly corresponds to the ultra-monotone variant.
	Therefore, the winning strategy is in fact also a winning strategy in the ultra-monotone cops-and-robber game. 
	As the ultra-monotone cops-and-robber game characterises tree-depth, this concludes the proof. Therefore, at some point in this winning strategy at least $\td(\graphG)$ cops must be placed and the result follows by the same proof as Theorem~\ref{thm:lb-treewidth-graph}, by replacing every reference to tree-width with tree-depth.
\end{proof}

	\section{Lower Bounds for Unbounded Arity} \label{s:unbounded-arity-lower-bound}


\label{sec:unbounded-arity}
Now we use the techniques of \cref{sec:main-tech} to prove Theorem~\ref{thm:main-lb}, which is our main technical contribution. We focus on the case of {\ctc}s since, as in \cref{sec:main-tech}, the techniques easily transfer to {\cdecc}s and {\ctf}s.

Recall, from \cref{ss:known-bounds} that \ucp{\graphclassA} is fixed-parameter tractable for classes of bounded submodular width. Moreover, from prior work we know that this width measure is asymptotically optimal~\cite{DBLP:conf/icdt/BerkholzV26}:
Berkholz and Vinall-Smeeth~\cite{DBLP:conf/icdt/BerkholzV26} showed a $\| \strucB \|^{\Omega(\subw(\strucA)^{1/4})}$ lower bound. We use the same hard right-hand side instances as Berkholz and Vinall-Smeeth, but analyse them using the adaptive-width. 
This allows us to apply  our cops-and-robbers framework to obtain Theorem~\ref{thm:main-lb}(1), which implies the previous lower bound. We restate this for concreteness.

\begin{theorem} \label[theorem]{thm:lower-bound-ctc-struc}
	For any $\sigma$-structure $\strucA$ with $\adw(\strucA) \geq w$ there exist arbitrary large structures $\strucB$ such that any {\ctc} computing $\Hom(\strucA,\strucB)$ has size
	$\tilde\Omega(\| \strucB \|^{w})$.
\end{theorem}

Recall that a class of structures $\graphclassA$ has bounded adaptive width iff it has bounded submodular width. More precisely, 
$\Omega(\subw(\strucA)^{1/4}) = \adw(\strucA) \leq \subw(\strucA)$~\cite{DBLP:journals/jacm/Marx13}.

Now we have the tools to proceed as in \cref{sec:main-tech}. First we present a cops-and-robbers variant capturing adaptive width. Then we describe the worst-case instances by Berkholz and Vinall-Smeeth~\cite{DBLP:conf/icdt/BerkholzV26}, which are a randomised version of the widely-known `AGM construction'~\cite{DBLP:journals/siamcomp/AtseriasGM13}. They satisfy a hypergraph version of containing no big bicliques.
After that, we prove our main theorem by slightly adjusting the proofs presented in \cref{ss:graph-bounds}.

\subsection{Cops and Robbers for Hypergraphs Width Measures}
\label{ss:adaptive-cnr}

We now introduce a variant of the cops-and-robbers game which captures the adaptive width of a hypergraph.

The \emph{adaptive cops-and-robbers game} is played on the Gaifman graph $\graphG$ of a hypergraph $\graphH$ and is played exactly as the
cops-and-robbers game on $\graphG$ except that at the start of the game the robber player chooses a fractional independent set $x \in \classFIS(\graphH)$, such that $x(v) \in \Q$ for all $x \in V(\graphH) = V(\graphG)$.  
We use the fractional independent set $x$ to measure the cost of a robber winning strategy. That is, for $q \in \Q$ and $x \in \classFIS(\graphH)$ as above, a strategy for the cops in the cops-and-robbers game on $\graphG$ is a \emph{$(q,x)$-winning strategy for the cops in the adaptive cops-and-robbers game on $\graphG$}, if the cops win every possible play played according to the strategy and for any position $(X,Y)$ reached during a play, it holds $x(X) \leq q$; i.e. the weight of the cops under the fractional independent set is at most $q$. If the cops have a $(q,x)$-winning strategy for every possible choice of $x$, then we say the cops have a \emph{$q$-winning strategy for the cops in the adaptive cops-and-robbers game on $\graphH$}.
This means that at any time the weight of the cops under the fractional independent set is at most $q$.

Intuitively, the choice of a fractional independent set at the start of the game exactly corresponds to the fact that $\adw(\graphH)$ is the maximum of the $\Fwidth{x}(\graphH)$ over all $x \in \classFIS(\graphH)$.
We obtain the following result showing the equivalence of the adaptive width of a hypergraph with the adaptive cops-and-robbers game.

\begin{theorem} \label{thm:adaptive-width-game}
	Let $\graphH$ be a hypergraph and $q \in \Q$.
	Then the cops have a $q$-winning strategy for the adaptive cops-and-robbers game on $\graphH$ if and only if $\adw(\graphH) \leq q$
\end{theorem}

\begin{proof}
	Suppose that the cops have a $q$-winning strategy for the adaptive cops-and-robbers game on $\graphH$. First observe that $\adw(\graphH) = \Fwidth{x}(\graphH)$ for some $x \in \classFIS(\graphH)$ such that $x(v) \in \Q$ for all $x \in V(\graphH)$. This follows from formulating adaptive width as a finite number of linear program, one for each $x \in \classFIS(\graphH)$, see the proof of \cite[Lemma 10]{DBLP:journals/mst/Marx11}. So it suffices to show that if the cops have a $q$-winning strategy for the adaptive cops-and-robbers game on $\graphH$ then $\Fwidth{x}(\graphH) \leq q$. 
	
	We know that the cops have a $(q,x)$-winning strategy in the adaptive cops and robbers game on $\graphG$, the Gaifmann graph of $\graphH$. The proof proceeds by showing that the cops have a winning strategy where the number of cops used is some function of $q$ in the (regular) cops and robbers game in a graph $\graphG^B$ obtained from $\graphG$ by replacing each vertex $v$ by a clique proportional in size to $x(v)$. As the cops and robbers game characterises tree-width, this gives us a tree-decomposition of $\graphG^B$, whose width depends on $q$. We then use this to construct a tree-decomposition of $\graphG$ (and therefore also of $\graphH$) of $x$-width at most $q$ which completes the proof. We now carry out this proof sketch.
	
	For each $v \in V(\graphH)$ we have that $x(v) = a_v/b_v$, for coprime non-negative integers $a_v, b_v$. We can also write $q = a/b$, for coprime non-negative integers $a,b$. Then we let $B$ be the lowest common multiple of $b$ and all the $b_v$ so that $B \cdot x(v)$ is a positive integer for all $v$, as well as $B \cdot q$. Let $\graphG^{B}$ be obtained from $\graphG$, as follows. We replace each vertex $v$ with $x(v) \cdot B$ copies $v_1, \dots, v_{a_v \cdot B}$
	which form a clique, i.e. $\{v_i, v_j\} \in E(\graphG^B)$ for all $i \neq j$. Moreover, there is an edge $\{u_i,v_j\}$ for $u \neq v$ iff $\set{u,v} \in E(\graphG)$. We write $C_v$ for the set of all copies of $v$.
	
	The cops can win the (regular) cops-and-robbers game on $\graphG^B$ by using their $q$-winning strategy in the adaptive cops and robbers game on $\graphG$, except that whenever they would place a cop on $v$ they instead place cops on all of $C_v$. An easy induction shows this is a winning strategy for the cops. At each stage in the game on $\graphG$ the cops cover some set of vertices $U$ with 
	$\sum_{v \in U} x(v) \leq q$.
	In the corresponding position in the game on $\graphG^B$ the cops cover $\bigcup_{v \in U} C_v$. This has size $\sum_{v \in U} x(v) \cdot B \leq q \cdot B$. 
	Therefore, the cops have a $(q \cdot B)$-wining strategy in the cops-and-robbers-game on $\graphG^B$. It follows that $\tw(\graphG^B) \leq q \cdot B$.
	
	Now let $(T^B, \beta^B)$ be a witnessing tree-decomposition. 
	From this we obtain a tree-decomposition $(T, \beta)$ of $\graphG$ as follows. The underlying tree $T$ is equal to $T^B$. Then for $t \in T$ and $v \in V(\graphG)$, we have that $v \in \beta(t)$ iff $v_i \in \beta^B(t)$ for all $i \in [a_v \cdot B]$. We next show that this is indeed a tree-decomposition of $\graphG$. For this let $C_v$ be the clique formed by copies of $v$ in $\graphG^B$. Let $\set{u,v} \in E(\graphG)$. Then $C_u \cup C_v$ is a clique in $\graphG^B$. Therefore, $C_u \cup C_v $ is contained in some bag $\beta^B(t)$ of $(T^B, \beta^B)$ and so $\{u,v\}$ is contained in the bag $\beta(t)$ of $(T, \beta)$. Moreover, the $t$ such that $v \in \beta(t)$ are precisely those with $C_v \subseteq \beta^B(t)$. Moreover, the bags containing $t_i$ in $(T^B, \beta^B)$ form a connected subtree of $T^B=T$ for every $i$. Since, 
	the intersection of two subtrees is a subtree, it follows that the bags containing $v$ are also a connected subtree of $T$. So $(T, \beta)$ really is a tree-decomposition of $\graphG$ (and therefore also of $\graphH$). 
	
	It remains to show that $\Fwidth{x}(T,\beta) \leq q$. To this end, let $\beta(t)$ be a bag of $(T, \beta)$. Then the bag $\beta^B(t)$ contains $C_v$ for every $v \in \beta(t)$. Moreover, $|C_v| = x(v) \cdot B$. Therefore, $\sum_{v \in \beta(t)} x(v) \cdot B \leq q \cdot B$. 
	It follows that $\Fwidth{x}(T,\beta) \leq q$, as required.
	
	The reverse direction follows by a standard argument. We just give a proof sketch (note that none of our other results rely on this direction). So suppose that $\adw(\graphH) \leq q$. We show that the cops have a $q$-winning strategy on $\graphH$. For this is suffices to show that the cops have a $(q,x)$ winning strategy on the Gaifmann graph $\graphG$ of $\graphH$, for every $x \in \classFIS(\graphH)$, such that $x(v) \in \Q$ for all $x \in V(\graphH)$. Since $\adw(\graphH) \leq q$ in particular $\Fwidth{x}(\graphH) \leq q$. Therefore, there exists a tree-decomposition $(T, \beta)$ of $\graphH$ such that $x(\beta(t)) \leq q$ for every vertex $t$ of $T$. Our cops winning strategy just follows this tree-decomposition; a standard technique for such games.
	
	In more detail, the cops player first places all cops on vertices occurring in $\beta(r)$ where $r$ is the root of the tree-decomposition. Then the robber must move to a connected component of $\graphG[V(\graphG) \setminus \beta(r)]$.  Let $t_1, \dots, t_{\ell}$ be the children of $r$ in $t$ and let $V_i$ be all those vertices occurring in a bag of a node occurring in the subtree of $T$ rooted at $t_i$. Then by the definition of a tree-decomposition there is no edge in $\graphG$ between a vertex of $V_i \setminus \beta(r)$ and $V_j \setminus \beta(r)$ for $i \neq j$. Therefore, every $\graphG[V_i \setminus \beta(r)]$ is a union of connected components of $\graphG[V(\graphG) \setminus \beta(r)]$. Suppose that the robber moves to a connected component of $\graphG[V_i \setminus \beta(r)]$. Then in the next round the cops move to $\beta(t_i)$. By the definition of a tree-decomposition the robber escape space does not grow and so the robber is located in $V_i \setminus \beta(t_1)$.  Therefore, repeating this strategy the cops move down a path in the decomposition $(T, \beta)$. When we reach a leaf of the tree-decomposition the robber is caught. Since at each stage the cops occupy a bag of the tree-decomposition and as $x(\beta(t)) \leq q$ for every vertex $t$ of the decomposition, it follows that this is a $q$-winning strategy for the cops. The result follows.
\end{proof}

Now we turn to the variants for the adaptive path-width and the adaptive tree-depth.
The games for them are the same as for adaptive width, except that after the robber plays chooses a fractional independent set, the players play out the invisible cops-and-robbers game on $\graphG$ and the ultra-monotone game on $\graphG$ respectively.
We call these games the adaptive invisible cops-and-robbers game and the adaptive ultra-monotone cops and robbers game respectively. 
The following results hold by an almost identical proof to Theorem~\ref{thm:adaptive-width-game}.

\begin{theorem} \label{thm:adaptive-path-width-game}
	Let $\graphH$ be a hypergraph and $q \in \Q$.
	Then the cops have a $q$-winning strategy for the adaptive invisible cops-and-robbers game on $\graphH$ if and only if $\adpw(\graphH) \leq q$
\end{theorem}

\begin{theorem} \label{thm:adaptive-depth-game}
	Let $\graphH$ be a hypergraph and $q \in \Q$.
	Then the cops have a $q$-winning strategy for the adaptive ultra-monotone cops-and-robbers game on $\graphH$ if and only if $\add(\graphH) \leq q$
\end{theorem}

\subsection{Right-Hand Side Instances}
\label{ss:bad-struc}
We now introduce the hard right-hand-side instances, which are randomised versions of the AGM construction~\cite{DBLP:journals/siamcomp/AtseriasGM13} introduced by Berkholz and Vinall-Smeeth~\cite{DBLP:conf/icdt/BerkholzV26}.
As the AGM instances are defined over databases, it is natural to first make the following simplification.

The \emph{individualisation} of a $\sigma$-structure $\strucA$ is obtained by giving every element of the universe a distinct colour; formally we extend $\sigma$ with a unary relation $P_a$ for every $a \in A$.
Then for $\sigma_{A} := \{ P_a \mid a \in A \}$, let $\strucA^{\text{id}}$ be the $\sigma \cup \sigma_{A}$ expansion of $\strucA$ with $P_a^{\strucA^{\text{id}}} = \{a\}$.
We call a $\sigma$-structure \emph{individualised}, if it is the individualisation of some structure.
Furthermore, we call a $\sigma \cup \sigma_{A}$-structure $\strucB$ \emph{$A$-coloured}, if $P_a^{\strucB}$ is a partition of the universe. The following lemma allows us to assume that $\strucA$ is individualised.

\begin{lemma}[\cite{DBLP:conf/icalp/BerkholzV23}, Lemma~14] \label[lemma]{lem:individualisation}
	Let $\strucA$, $\strucB$ be $\sigma$-structure, $\strucA^{\text{id}}$ be the individualisation of $\strucA$ and $\strucB'$ be an $A$-coloured $\sigma \cup \sigma_{A}$-expansion of $\strucB$.	
	If every {\ctc} computing $\Hom(\strucA^{\text{id}},\strucB')$ has size at least $s$, then every {\ctc} computing $\Hom(\strucA,\strucB)$ has size at least $s$.
\end{lemma}
By standard arguments, we may also assume that  every  relation in $\strucA$ contains at most one tuple~\cite[Section~6.2.1]{DBLP:conf/icdt/BerkholzV26}, i.e. that for every $R \in \sigma$, we have that $|R^{\strucA}| \leq 1$.
From now on, we always make this assumption implicitly.
Now we can construct the right-hand side random instances.
\begin{definition}
	Let $\strucA$ be an individualised $\sigma$-structure,
	 let $x \in \classFIS(\graphH(\strucA))$ be a fractional independent set on $\graphH(\strucA)$, and let 
	 $N$ be a sufficiently big integer.
	We define the \emph{random structure $\strucB$ induced by $x$ with relations bounded by $N$} as follows.
	For every $a \in A$, we introduce $N^{x(a)}$ fresh elements and colour each with $P_a$.
	For every relation $R \in \sigma$ of arity $r$ and every tuple $t = (a_1,...,a_r) \in R^\strucA$, let
	\[
	R_{t, AGM}^{\strucB} := \{(b_1,...,b_r) \mid b_i \in P_{a_i} \text{ and for all $i,j \in [r]$ if } a_i = a_j \text{ then } b_i = b_j \}.
	\]
	Then $R^\strucB$ is a random subset of $R_{AGM}^{\strucB} := \bigcup_{t \in R^{\strucA}} R_{t, AGM}^{\strucB}$ where every tuple is included independently with probability $1/2$.
\end{definition}

Note that if we remove the randomness, i.e. we let $R^\strucB := R_{AGM}^{\strucB}$ for all $R \in \sigma$, this is exactly the construction from the lower bound of the AGM bound~\cite{DBLP:journals/siamcomp/AtseriasGM13}. There $x\in \classFIS(\graphH)$ is chosen to be a maximum fractional independent set, i.e. such that $x(A) = \rho^*(\strucA)$. Here we choose $x = x_{\strucA}$, where $x_{\strucA}$ is any fractional independent set such that $\adw(\graphH) = \Fwidth{x_\strucA}(\graphH)$ such that $x(v) \in \Q$ for all $x \in V(\graphH)$. It is known that such $x_\strucA$ exists, since we can formulate adaptive width as a finite number of linear program, one for each $x \in \classFIS(\graphH)$, see the proof of \cite[Lemma 10]{DBLP:journals/mst/Marx11}.

The central property of the random graphs in \cref{ss:bad-instances} is that they contain no bicliques of size $3 \log n$, where $n$ is the number of vertices in the graph.
The following definition generalises this property to structures for an arbitrarily chosen $N \in \N$.

\begin{definition}\label[definition]{def:scattered}
	Let $N \in \N$, and $\strucB$ be a $\sigma$-structure.
	Then we say that $\strucB$ is \emph{$N$-scattered} 
	if for every relation $R \in \sigma$
	for all $S,T \subseteq 2^B$
	such that 
	for any $s\in S,t \in T$ it holds that $s\cup t = \makeset(\bar r)$
	for some $\bar r \in R^{\strucB}$, 
	we have that
	either $|S| \leq 3 \log N$ or $|T| \leq 3 \log N$.
\end{definition}
This is a slight variation of the definition of Berkholz and Vinall-Smeeth~\cite{DBLP:conf/icdt/BerkholzV26}.
The following lemma shows that $N$-scattered instances $\strucB$ exist such that $\Hom(\strucA, \strucB)$ is large. It is proven by showing that the random structure induced by $x_\strucA$ with relations bounded by $N$, satisfies these conditions with non-zero probability.
\begin{lemma}[\cite{DBLP:conf/icdt/BerkholzV26}, Lemma~30] \label[lemma]{lem:bad-struc}
	For every individualised $\sigma$-structure $\strucA$, there exists a constant $c(\|\strucA\|)$ such that for every sufficiently large integer $N$ there exists an $A$-coloured $\sigma$-structure $\strucB = \strucB(\strucA, N)$ with $\|\strucB\| \leq \|\strucA\| \cdot N$, and $|\dom(a)| \leq N^{x_\strucA(a)}$ for all $a \in A$, such that
	\begin{enumerate}
		\item $|\Hom(\strucA, \strucB)| \geq c(\|\strucA\|) \cdot  N^{x_{\strucA}(A)}$ and \label{big_instance}
		\item $\strucB$ is $N$-scattered. \label{nonuni}
	\end{enumerate}
\end{lemma}
\begin{proof}
	We proceed by showing that the probability that $\strucB$, the random structure induced by $x_{\strucA}$ with relations bounded by $N$, satisfies the lemma is greater than zero. We begin with the following claim.
	\begin{proof_claim}
		Let $N > 0$ and let $\strucB$ be the random structure induced by $x_{\strucA}$ with relations bounded by $N$. Then the probability that $\strucB$ is $N$-scattered tends to one as $N \to \infty$.
	\end{proof_claim}
	\begin{subproof}
		This is a standard union bound argument.
		The probability that $\strucB$ is not $N$-scattered is equal to the probability that there exists some $R \in \sigma$ and some $(S,T)$ with $|S| \geq 3 \log N$ and $|T| \geq 3 \log N$ such that for all $s\in S$ and $t \in T$ we have that $s \cup t \in \makeset(\bar r)$ for some $\bar r \in R^\strucB$.
		If we have such a violation, then we have a violation where $|S| = |T| = 3\log(N) := k$.
		
		There are $\binom{N}{k}$ possibilities to choose such a set $S$ and $\binom{N}{k}$ possibilities to choose such a set $T$.
		Since for a fixed $R \in \sigma$, $R^\strucA$ contains only one tuple, for every $s \cup t, s\in S, t \in T$ there exists at most one tuple $\bar r \in R^\strucB$ such that $\makeset(\bar r)= s \cup t$.
		Further, $r \in R^\strucB$ with probability at most $1/2$ by construction.
		Hence, for any fixed $s,t$, the probability that $s \cup t = \makeset(\bar r)$ for some $\bar r \in R^\strucB$ is at most $1/2$.
		
		Now let for $R \in \sigma$, $P_R$ be the probability that there exists a pair $(S,T)$ with $|S| = |T| = k = 3 \log N$ such that for all $s\in S$ and $t \in T$ we have that $s \cup t \in \makeset(\bar r)$ for some $\bar r \in R^\strucB$.
		Then by the union bound
		\begin{equation*}
			P_R \leq \binom{N}{k}^2 \cdot 2^{- k^2} \leq N^{2k} \cdot 2^{- k^2} 
			\leq  2^{2 k \log(N) - k^2}
			= 2^{6 \log^2(N) - 9 \log^2(N)}
			= 2^{- 3 \log^2 N}
		\end{equation*}
		Now let $P$ be the probability that there exists some $R \in \sigma$ such that there exists a pair $(S,T)$ with $|S| = |T| = k = 3 \log N$ such that for all $s\in S$ and $t \in T$ we have that $s \cup t \in \makeset(\bar r)$ for some $\bar r \in R^\strucB$.
		Then again by the union bound $P \leq \sum_{R \in \sigma} P_R$.
		Since $|\sigma|$ is constant and all $P_R$ get arbitrarily small for large $N$, we have that $P$ get arbitrarily small for large $N$.
		This proves the claim. 
	\end{subproof}
	
	\noindent 		
	It remains to analyse  the probability that (\ref{big_instance}) holds in $\strucB$. So let $X = |\Hom(\strucA, \strucB)|$. Consider a map $h \colon A \to B$, where $B$ is the universe of $\strucB$, such that $h(a) \in P_a$ for all $a \in A$. For $R \in \sigma$, let $\bar{a}_R$ be the unique element of $R^{\strucA}$. 
	Then the probability that $h \in \Hom(\strucA, \strucB)$ is exactly the probability that $h(\bar{a}_R) \in R^{\strucB}$ for every $R \in \sigma$. This occurs with probability $2^{-|\sigma|} =: \delta$. Since the total number of such maps $h$ is equal to $\prod_{a \in A} N^{x_{\strucA}(a)} = N^{x_{\strucA}(A)}$, we obtain that $\mathbb{E}[X] = \delta N^{x_{\strucA}(A)}$. Let $P$ be the probability that $X \ge \mathbb{E}[X]/8$. Then by a straightforward calculation we obtain.
	\[
	\delta N^{x_{\strucA}(A)} = \mathbb{E}[X] \le (1-P) \cdot \frac{\mathbb{E}[X]}{8} + P \cdot N^{x_{\strucA}(A)}.
	\]
	Rearranging, it follows that $P \ge \frac{7\delta}{8-\delta}$ so since $\delta = 2^{-\|A\|}$ it follows that $P = 2^{-\Omega(\|A\|)}$. This completes the proof since $P$ is positive and independent of $N$.
\end{proof}

Parallelly to the graph case, if $\strucA$ is $N$-scattered, it implies that certain variables have a small image. Formally, a variable $v \in A$ is \emph{$N$-small in $S \subseteq \Hom(\strucA, \strucB)$}, if 
\[
|\img_{S}(a)| = |\{b \mid h(a)=b, h\in S\}| \le 3\log N.
\]
We show the following lemma, which resembles \cref{lem:rectangle-smallvert-full-version}.
\begin{lemma}
	\label{lem:rectangle-smallvert-struc-full-version}
	Let $\strucA, \strucB$ be $\sigma$-structures, where $\strucB$ is $N$-scattered, and $R \in \sigma$. Further, let $(Y,Z)$ be a partition of $A$, $Q \subseteq \Hom(\strucA, \strucB)$ be a $(Y,Z)$-rectangle, $\bar{a} \in R^{\strucA}$, and $a,b \in \makeset(\bar{a})$ such that $a \in Y$ and $b \in Z$.
	Then either $a$ or $b$ must be $N$-small in $Q$.
\end{lemma}
\begin{proof}
	Let $u \in \img_{Q}(a)$ and $v \in \img_{Q}(b)$. Then there exists $h_u, h_v \in Q$ such that $h_u(a) = u$ and $h_v(b) = v$. Since $Q$ is a $(Y,Z)$-rectangle we also have that 
	\[
	h := h_u \restrict_{Y} \times\; h_v \restrict_{Z}\; \in Q \subseteq \Hom(\strucA, \strucB).
	\]
	Since $\set{a,b} \subseteq \makeset(\bar{a})$ and $\bar{a} \in R^{\strucA}$ and $h$ is a homomorphism from $\strucA$ to $\strucB$ it follows that $h(\bar{a}) \in R^{\strucB}$. Then
	\[
	\{(h_u \restrict_{Y}\times h_v \restrict_{Z})(\bar a) \mid u \in \img_Q(a), v \in \img_Q(b)\} \subseteq R^\strucB
	\]
	If $|\img_Q(a)| \geq 3 \log N$ and $|\img_Q(b)| \geq 3 \log N$, then $|\{\makeset(h_u(\bar a) \restrict_{Y}) \mid u \in \img_Q(a)\}|\geq 3 \log N$ and $|\{\makeset(h_v(\bar a) \restrict_{Z}) \mid v \in \img_Q(b)\}|\geq 3 \log N$, because $\strucB$ is $A$-coloured. This is a contradiction to the $N$-scatteredness of $\strucB$
\end{proof}
The following lemma extends~\cref{cor:circuit-smallvert} and shows how $N$-scatteredness implies the existence of small vertices at any gate of the circuit. 

\begin{corollary}
	\label[lemma]{cor:circuit-smallvert-struc}
	Let $\strucA$, $\strucB$ be $\sigma$-structures, where $\strucB$ is $N$-scattered, let $g$ be a gate of a {\ctc} $C$ computing $\Hom(\strucA, \strucB)$, and let $R \in \sigma$. Further, let $\bar{a} \in R^{\strucA}$, and $a,b \in \makeset(\bar{a})$ such that $a \in \vardown(g)$ and $b \in \varup(g)$.
	Then either $a$ or $b$ are $N$-small in $S(C \mid g)$.
\end{corollary}
\begin{proof}
	By \cref{lem:circuit-rectangle-full-version} we have that $S(C \mid g)$ is a rectangle over the partition $(\vardown(g), \varup(g))$.
	If $g$ is a gate of $C$ then $S(C \mid g)$ is a rectangle over the partition $(\vardown(g), \varup(g))$, by \cref{lem:circuit-rectangle-full-version}.
	Since $\strucB$ is $N$-scattered, for $a \in \vardown(g)$, $b \in \varup(g)$, either $a$ or $b$ are $N$-small in $S(C \mid g)$ by Lemma~\ref{lem:rectangle-smallvert-struc-full-version}. 
\end{proof}
\subsection{Lower Bounds for Structures}
\label{ss:lower-bounds-struc}
Let $C$ be a {\ctc} computing $\Hom(\strucA, \strucB)$, where $\strucB$ is chosen according to \cref{lem:bad-struc}. Now the cops are placed on the set of variables which are $N$-small at a wire, i.e. on the set 
\[ 
X(w):= \setcond{a \in A}{|\img_S(a)| \leq 3 \log N}.
\]

To prove a lower bound on $|C|$ we use the following high level strategy, parallel to Lemma~\ref{lem:path-is-partial-play-ctc}. First we show that the positions occurring along any proof tree of $C$ encode a cop winning strategy in the cops and robbers game on $\strucA$. Recall, that if $\strucA$ has high adaptive width, then the required cost of deploying cops in any cop winning strategy is high. Therefore, there is some wire $w$ in every proof tree where $x_\strucA(X(w))$ is large. This upper bounds the size of $S(C \mid w)$. It is then easy to obtain a lower bound on $|C|$, via standard arguments drawing from the work of Bova, Capelli, Mengel, and Slivovsky~\cite{DBLP:conf/ijcai/BovaCMS16}.

Again, the circuit does not encode a winning strategy in the adaptive cops-and-robber game, but for the explicit-escape-space variant as described in \cref{sec:CnR}.

The partition chosen by the cops and the escape space of the robber are chosen like in \cref{lem:path-is-partial-play-ctc}.
We define $Y(X,w') := \vardown(w') \setminus X$, that is all variables occurring below a wire $w'$ which are not in $X$. Similarly, we define $Y(X, g):= \vardown(g) \setminus X$ for a gate $g$.
Then we define a partition $\mathcal{P}(X,g)$ of $Y(X,g)$ as follows:
\[
\mathcal{P}(X,g):=
\begin{cases}
	\{Y(X,g)\},& \text{if $g$ is a $\cup$-gate or an input gate
	}\\
	\{Y(X,w'_1),\dots,Y(w,w'_k)\},
	&\text{if $g$ is a $\times$-gate with incoming wires $w'_1, \dots, w'_k$.} 
\end{cases}
\]
Observe that if $g$ is a $\times$-gate with incoming wires $w'_1, \dots, w'_k$ we have that $\vardown(w'_i) \cap \vardown(w'_j) = \emptyset$ for all $i \neq j$, by the definition of a {\ctc}. Therefore, $Y(X,w'_i) \cap Y(X,W'_j)$ are disjoint for all $i \neq j$. Since also $\bigcup_{i \in [k]} \vardown(w'_i) = \vardown(g)$ it follows that $\mathcal{P}(X,g)$ really is a partition of $Y(X,g)$.

Now we can describe the position corresponding to wire $w = (g,p)$ in $C$. As mentioned the cops lie on $X(w)$, the $N$-small vertices at wire $w$. Before the cops choose a partition, the robber escape space is $Y(X(w), g)$: the variables in $C_g$ except the $N$-small variables occupied by the cops. The cops then choose the partition $\mathcal{P}(X(w),g)$ of $Y(X(w),g)$ and the robber has to declare which part of the partition they are in. This leads to a final escape space of the form $Y(X(w),w')$ for some wire $w'$ whose head is $g$. This follows even in the case where $g$ is a $\cup$-gate as then $Y(X(w),g) = Y(X(w), w')$ for any incoming wire $w'$ to $g$.

\begin{lemma}
	Let $\strucA$, $\strucB$ be $\sigma$-structures, where $\strucB$ is $N$-scattered.
	Let $C$ be a {\ctc} computing $\Hom(\strucA, \strucB)$, and $w_1,\dots, w_{j}$ be a sink-rooted wire-path. Then
	\[
	\mathsf{CR}(w_1, \dots, w_j) := (X(s),Y(X(s),w_1)),(X(w_1), Y(X(w_1), w_2)), \dots, (X(w_{j-1}), Y(X(w_{j-1}, w_j))
	\]
	is a monotone partial play of the explicit-escape-space adaptive cops-and-robber game on $\graphG$, where in position $X(w)$ the cops use partition $\mathcal{P}(X(w),g)$, where $g$ is the tail of $w$.
	Moreover, if the tail of $w_j$ is an input gate $\mathsf{CR}(w_1, \dots, w_j), (X(w_j), \emptyset)$ with the same rules is a cop-winning play.
\end{lemma}
\begin{proof}
	For the base case, note that $X(s)$ is obviously a monotone move for the cops. The robber can move anywhere in $V(\graphG) \setminus X(s) = Y(X(s), s)$, and then the round ends by the cop player choosing the partition $\mathcal{P}(X(s),s)$. If $s$ is a $\cup$-gate this is the trivial partition so is clearly a valid cops move. So suppose instead that $s$ is a $\times$-gate with incoming wires $w'_1, \dots, w'_k$. Then we need to argue that  $\graphG[Y(X(s), w'_i)]$ is a union of connected components of $\graphG[Y(X(s), s)]$, for every $i \in [k]$. Assuming this is the case, the robber can always choose $Y(X(s), w_1) = \vardown(w_1) \setminus X(s)$ to be his escape space, which concludes the base case.
	
	So for the base case, it remains to show that each $\graphG[Y(X(s), w'_i)] = \var(w'_i)\setminus X(s)$ is a union of connected components.
	So suppose, seeking a contradiction, that this is not the case for some $i \in [k]$. Then there is a relation $R \in \sigma$ and a tuple $\bar{a} \in R^\strucA$ with $a,b \in \makeset(\bar{a})$ such that $a \in Y(X(s), w'_i)$ and $b \in Y(X(s), w'_j)$ for some $j \in [k] \setminus \set{i}$. Therefore, $a,b \notin X(s)$, i.e. neither $a$ or $b$ is $N$-small at $s$. But on the other hand, since $i \neq j$ we have that $a \in \vardown(w'_i) := \varup(g')$ and $b\in \varup(w'_i) := \varup(g')$, where $g'$ is the tail of $w'_i$. Therefore,
	by \cref{cor:circuit-smallvert-struc}, at least one of $a$ and $b$ is $N$-small in $S(C \mid g')$. And since $s$ is a $\times$-gate we have that $S(C \mid s) = S(C \mid g')$. Therefore, either $a$ or $b$ is $N$-small at $s$, a contradiction.
	
	For the inductive step, let $j \geq 1$ and $w_1,\dots,w_{j+1}$ be a chain of gates starting from the sink. By the induction hypothesis we know that $\mathsf{CR}(w_1, \dots, w_j)$
	is a partial monotone play of the explicit-escape-space cops-and-robber game on $\graphG$ and we need to show that $\mathsf{CR}(w_1, \dots, w_{j+1})$ is as well.
	
	Moving the cops from $X(w_{j-1})$ to $X(w_{j})$ is a valid cops move.
	Recall, that in the game the cops on $X(w_{j-1}) \setminus X(w_{j})$ are removed, then the robber can move; we call this position the \emph{intermediate position}. After the robber moves
	the rest of the cops are `helicoptered in' so that $X(w_{j})$ is covered. The next claim shows that in the intermediate position the escape space of the robber does not grow. In particular, this shows that the cops strategy is monotone.
	
	\begin{proof_claim} \label{claim:int-pos-monotone-treewidth-struc}
		In the intermediate position, $V(\graphG) \setminus Y(X(w_{j-1}),w_j)$ remains inaccessible to the robber.
	\end{proof_claim}
	\begin{subproof}
		In the intermediate position the remaining cops lie on $X(w_{j-1}) \cap X(w_{j})$ and the robber starts in $Y(X(w_{j-1}),w_j) = \vardown(w_{j}) \setminus X(w_{j-1})$. We need to show that the robber cannot move anyway outside of $Y(X(w_{j-1}),w_j)$, i.e. to anywhere in
		\[
		V(\graphG) \setminus Y(X(w_{j-1}), w_j) 
		= \varup(w_j) \cup X(w_{j-1})
		= \varup(w_{j}) \cup (X(w_{j-1}) \cap \vardown(w_{j-1})). 
		\]
		
		We first show that $X(w_{j-1}) \cap \vardown(w_{j-1}) \subseteq X(w_{j-1}) \cap X(w_{j})$, i.e. that this set is still occupied by the cops in the intermediate position. Towards this,  the key observation is that 
		\[
		S(C \mid w_j) \restrict_{\vardown(w_{j-1})} \subseteq S(C \mid w_{j-1}) \restrict_{\vardown(w_{j-1})}.
		\]
		From this it follows that 
		$X(w_{j-1}) \cap \vardown(w_{j-1}) \subseteq X(w_{j}) \cap \vardown(w_{j-1})$. In particular, $X(w_{j-1})\cap\vardown(w_{j-1})= (X(w_{j-1})\cap X(w_j))\cap \vardown(w_{j-1})$. So $X(w_{j-1}) \cap \vardown(w_{j-1}) \subseteq X(w_{j-1}) \cap X(w_{j})$, as claimed.
		
		It remains to show that $\varup(w_{j}) \setminus (X(w_{j-1}) \cap X(w_j))$ remains inaccessible to the robber in the intermediate position. Note that $\varup(w_{j}) = \varup(g)$, where $g$ is the tail of $w_j$.
		Let $R \in \sigma$, $\bar{a} \in R^\strucA$, and $\set{a,b} \subseteq \makeset(\bar{a})$, with $a \in \varup(g) \setminus  (X(w_{j-1}) \cap X(w_j))$ and $b \in \vardown(g) \setminus (X(w_{j-1}) \cap X(w_j))$. By \cref{cor:circuit-smallvert-struc}, either $a$ or $b$ is $N$-small in $S(C \mid g)$. 
		The same variable is therefore also $N$-small in $S(C \mid w_{j-1})$. Thus one of $a$ or $b$ is contained in $X(w_{j-1}) \cap X(w_j)$, a contradiction. Therefore, there is no such edge $\{a,b\}$. 
		It follows that $\varup(w_{j}) \setminus (X(w_{j-1}) \cap X(w_j))$ remains inaccessible to the robber, as required.
	\end{subproof}

	We next analyse the escape space of the robber when the cops land their helicopters. By claim~\ref{claim:int-pos-monotone-treewidth-struc} in the intermediate position the escape space of the robber is $Y(X(w_{j-1}), w_j) = \vardown(w_j) \setminus X(w_{j-1})$. Therefore, once the cops land on $X(w_{j})$ we have that the escape space is $\vardown(w_{j}) \setminus X(w_{j}) = Y(X(w_{j}),g)$, where $g$ is the tail of $w_j$.
	
	Recall, that the cops choose the partition  $\mathcal{P}(X(w_j),g)$ of the escape space.
	We have to show that any connected component is fully contained in an element of the partition.
	If $g$ is a $\cup$-gate, $\mathcal{P}(X(w_j),g)$ is the trivial partition so this clearly holds.
	So suppose instead that $g$ is a $\times$-gate with incoming wires $w'_1,...,w'_k$. We need to argue that $\graphG[Y(X(w_j),w'_i)]$ is a union of connected components of $\graphG[Y(X(w_j),g)]$ for every $i \in [k]$.
	Assuming this is the case, the robber can always choose $Y(X(w_j),w_{j+1}) = \var(w_{j+1}) \setminus X(w_j)$ to be his escape space, concluding the induction step.
	
	So it remains to show that each  $\graphG[Y(X(w_j),w'_i)]  = \var(w'_i)\setminus X(w_j)$ is a union of connected components.
	Suppose, seeking a contradiction, that this is not the case for some $i \in [k]$. Then there is a relation $R \in \sigma$ and a tuple $\bar{a} \in R^\strucA$ with $a,b \in \makeset(\bar{a})$ such that $a \in Y(X(w_j), w'_i)$ and $b \in Y(X(w_j), w'_j)$ for some $j \in [k] \setminus \set{i}$. Therefore, $a,b \notin X(w_j)$, i.e. neither $a$ or $b$ is $N$-small at $w_j$. But on the other hand, since $i \neq j$ we have that $a \in \vardown(w'_i)$ and $b\in \varup(w'_i)$, where $g'$ is the tail of $w'_i$. Therefore,
	by \cref{cor:circuit-smallvert-struc}, at least one of $a$ and $b$ is $N$-small in $S(C \mid g')$. And since $g$ is a $\times$-gate we have that $S(C \mid g) = S(C \mid g')$. Therefore, either $a$ or $b$ is $N$-small at $g$ and thereby at $w_j$, a contradiction.

	Finally, suppose the tail of $w_j$ is an input gate $g_{\text{in}}$ labelled with $v \mapsto d$.
	Then $\vardown(w_j) = \{v\}$ and $Y(X(w_{j-1}), w_j) = \vardown(w_j) \setminus X(w_{j-1}) \subseteq \{v\}$. $X(w_j)$ certainly contains $v$ and is by the argumentation above a monotone move with $Y(X(w_j), g_{\text{in}}) = \emptyset$, and thereby $\mathcal{P}(X(w_j), g_{\text{in}}) = \emptyset$. Hence the resulting escape space of the robber is empty. 
	Therefore, as their next move the cops may declare the play to be over, making it a winning play for the cops.
	This concludes the proof of the lemma.
\end{proof}

Analogously to \cref{cor:proof-tree-is-strategy-ctc} we show, that any proof tree encodes a winning strategy for the cops.
\begin{corollary}
	\label[corollary]{cor:proof-tree-is-strategy-ctc-struc-full-version}
	Let $\strucA,\strucB$ be $\sigma$-structures, such that $\strucB$ is $N$-scattered. Further let $C$ be a {\ctc} computing $\Hom(\strucA,\strucB)$, $T \in \PT(C)$ be a proof tree of $C$, and $w_1, \dots, w_j$ be a sink-rooted wire-path of $T$.
	Then the following is a winning-strategy for the cops in the explicit-escape-space cops-and-robber game:
	\begin{itemize}
		\item For every partial play $\mathsf{CR}(w_1, \dots, w_j)$ the cops choose $X(w_j)$ as their next position.
		\item The cops choose the partition $\mathcal{P}(X(w_j),g)$ of the resulting escape space, where $g$ is the tail of $w_j$.
		\item Afterwards, if the tail of $w_j$ is an input node, the cops to declare the play to be over.
	\end{itemize}
	Slightly abusing notation, we define $w_j:=s$ for the empty wire-path, where $s$ is the unique sink of $C$.
\end{corollary}
Thus there exists the following bound on $|S(C \mid w_T)|$.
\begin{corollary}
	\label[corollary]{cor:proof-tree-wire-bound-struc}
	Let $\strucA$ be an individualised $\sigma$-structure, $\strucB$ an $A$-coloured $\sigma$-structure provided by \cref{lem:bad-struc}, and $C$ be a {\ctc} computing $\Hom(\strucA,\strucB)$.
	Then in every proof tree $T$ of $C$, there exists a wire $w_T$ of $T$ such that
	\[
	|S(C \mid w_T)| \leq N^{x_{\strucA}(A) - \adw(\strucA)} \cdot (3 \log N)^{|X(w_T)|}.
	\]
\end{corollary}
\begin{proof}
		Recall that in every winning strategy for the cops in the explicit-escape-space adaptive cops-and-robber game on $\strucA$, where the robber chooses before the game the fractional independent set $x_{\strucA}$, there is a position, where at least $\adw(\strucA)$ cops are deployed.
		Therefore, by \cref{cor:proof-tree-is-strategy-ctc-struc-full-version}, for every proof tree $T$ of $C$, there is a wire $w_T$ such that $x_{\strucA}(X(w_T)) \geq \adw(\strucA)$.
		We know by definition, that every variable in $X(w_T)$ is $N$-small in $S(C \mid w_T)$, yielding
		\[
		|S(C \mid w_T)|
		\leq N^{x_{\strucA}(A) - x_{\strucA}(X(w_T))} \cdot (3 \log N)^{|X(w_T)|} 
		\leq N^{x_{\strucA}(A) - \adw(\strucA)} \cdot (3 \log N)^{|X(w_T)|}. \qedhere
		\]
\end{proof}
From this we can easily obtain~\cref{thm:lower-bound-ctc-struc}, by a slight variation of the proof of~\cref{thm:lb-treewidth-graph}.

\begin{proof}[Proof of Theorem~\ref{thm:lower-bound-ctc-struc}]	
	Let $\strucA^{\text{id}}$ be the individualisation of $\strucA$, $\epsilon > 0$, $N$ be sufficiently big and let $\strucB' = \strucB(\strucA^{\text{id}}, N)$ be the $\sigma \cup \sigma_{A}$-structure provided by \cref{lem:bad-struc}. Let further $C$ be a {\ctc} computing $\Hom(\strucA^{\text{id}}, \strucB')$.
	
	By \cref{cor:proof-tree-wire-bound-struc}, we can associate with every proof tree $T \in \PT(C)$ a wire $w_T \in T$ such that $|S(C \mid w_T)| \leq N^{x_{\strucA}(A) - \adw(\strucA)} \cdot (3 \log N)^{|X(w_T)|}$.
	Then for $W(C) := \{w_T \mid T \in T(C)\}$ we obtain
	\[
	\bigcup_{T \in W(C)} S(C \mid w) = \bigcup_{T \in \PT(C)} S(C \mid w_T) = S(C).
	\]
	Furthermore, for $w^* := \argmax_{w \in W(C)}|X(w)|$, $|X(w^*)|$ is a constant only depending on $\strucA$. For $d(\|\strucA\|) := \max_{\strucA': \|\strucA'\| = \|\strucA\|}|X(w^*)|$ then overall $|X(w_T)| \leq |X(w^*)| \leq d(\|\strucA\|)$, and hence
	\[
	N^{x_{\strucA}(A) - \adw(\strucA)} \cdot (3 \log N)^{|X(w_T)|}
	\leq N^{x_{\strucA}(A) - \adw(\strucA)} \cdot (3 \log N)^{d(\|\strucA\|)}
	\]
	To shorten the notation, we write $U := N^{x_{\strucA}(A) - \adw(\strucA)} \cdot (3 \log N)^{d(\|\strucA\|)}$ and get
	\begin{equation*}
		|S(C)| 
		\;\leq\; \sum_{w \in W(C)} |S(C \mid w)|
		\;\leq\; \sum_{w \in W(C)} U
		\;\leq\; |W(C)| \cdot U
		\;\leq\; |C| \cdot U
	\end{equation*}
	
	Since by \cref{lem:bad-struc} it holds $|S(C)|= |\Hom(\strucA,\strucB)| \geq c(\|\strucA\|) \cdot N^{x_{\strucA}(A)}$, overall
	\begin{align*}
		|C| \geq \frac{|S(C)|}{U}
		\geq \frac{c(\| \strucA \|) \cdot N^{x_{\strucA}(\strucA)}}{U}
		= \frac{c(\| \strucA \|) \cdot N^{x_{\strucA}(\strucA)}}{N^{x_{\strucA}(\strucA) - \adw(\strucA)} \cdot (3 \log N)^{d(\|\strucA\|)} }
		= \tilde \Omega \left({\| \strucB \|}^{\adw(\strucA)} \right),
	\end{align*}
	where the last step holds since $\|\strucB\| \leq \|\strucA\| \cdot N$ and $(3 \log N)^{d(\strucA)}$ is poly-logarithmic.
	
	Then by \cref{lem:individualisation}, any circuit $C'$ computing $\Hom(\strucA, \strucB)$, where $\strucB$ is the $\sigma$-reduct of $\strucB'$, has size at least $\tilde \Omega \left({\| \strucB \|}^{\adw(\strucA)}\right) $.
\end{proof}

Finally, by the same argument as in \cref{ss:mod-argument}, and verbatim the same proofs, we achieve the following bounds for {\cdecc s} and {\ctf s}.
\begin{corollary} \label[corollary]{cor:lower-bound-cdecc-struc}
	For any $\sigma$-structure $\strucA$ there exist arbitrary large structures $\strucB$ such that any {\cdecc} of $\Hom(\strucA, \strucB)$ has size
	$\tilde \Omega(\| \strucB \|^{\adpw(\strucA)})$.
\end{corollary}

\begin{corollary} \label[corollary]{cor:lower-bound-ctf-struc}
	For any $\sigma$-structure $\strucA$ there exist arbitrary large structures $\strucB$ such that any {\ctf} of $\Hom(\strucA, \strucB)$ has size
	$\tilde \Omega(\| \strucB \|^{\add(\strucA)})$.
\end{corollary}

	\newpage

	\bibliographystyle{ACM-Reference-Format}
	\bibliography{biblio.bib}

\end{document}